\documentclass[%
 reprint,
superscriptaddress,
 amsmath,amssymb,
 aps,
]{revtex4-2}

\usepackage{graphicx}
\usepackage{dcolumn}
\usepackage{bm}
\usepackage{soul}
\usepackage[dvipsnames]{xcolor}
\usepackage{rotating}

\usepackage{array,multirow,graphicx}
\usepackage{tabularx}

\begin{document}


\title{Effective Gate Voltage as a Framework for Modeling Transient Charge Transport in Electrolyte-Gated Transistors
}%

\author{Keli Fabiana Seidel}%
 \email{keliseidel@utfpr.edu.br}
\affiliation{Universidade Tecnológica Federal do Paraná - UTFPR}%

\author{Jéssica Nayara Patrzyk}
 \affiliation{Universidade Federal do Paraná - UFPR}

\author{Wesley Astudillo de Oliveira}
 \affiliation{Universidade Tecnológica Federal do Paraná - UTFPR}

\author{José Pedro Mansueto Serbena}%
\affiliation{Universidade Federal do Paraná - UFPR}%



\date{\today}

\begin{abstract}

Understanding the interplay between ionic dynamics and electronic transport is essential for controlling device operation and reproducibility. This work introduces an effective gate voltage ($V_{\mathrm{G,eff}}$) as a phenomenological quantity describing transient coupling in electrolyte-gated transistors (EGTs). This interfacial coupling is characterized by relaxation times. Derived from the charging and/or discharging dynamics of an equivalent RC circuit, VG,eff accounts for finite ionic response times and represents the time-dependent voltage modulating the semiconductor channel. Single or double-exponential functions describe one or two effective ionic relaxation contributions, and $V_{\mathrm{G,eff}}$ is incorporated into a conventional accumulation-mode field-effect transistor model. For suitable relaxation times, simulated output curves reproduce the absence of an initial linear regime at low drain–source voltages, even under ohmic contact conditions, owing to delayed ionic modulation. When competing processes have substantially different time constants, the curves exhibit humps near the linear to saturation transition, followed by decreasing current in the saturation region. Transfer curves exhibit hysteresis and/or current maxima during the backward sweep rather than at the maximum applied gate voltage. The framework is extended to competing contributions associated with cation and anion dynamics. Under square-wave gate excitation and constant drain–source bias, differences in their timescales generate transient current spikes resembling those observed in neuromorphic transistors. By linking ionic relaxation to electronic transport through a single effective quantity, this framework provides a unified phenomenological interpretation of transient waveforms, output characteristics, and transfer hysteresis, clarifying how ionic timescales and competing modulation processes shape EGT operation.
\end{abstract}

\maketitle

\section{Introduction}
\par Electrolyte-gated transistors (EGTs) operate through the coupling between ionic and electronic transport \cite{EGTs_operation_modes_Magnus_berggren,Kergoat_horowitz_2012_EGT_sensors_OECTs_to_EGOFETs,DOuglas_coutinho_2023_EGT_modes_operation}. For EGTs operating under accumulation mode, depending on the applied bias and the physicochemical properties of the electrolyte and semiconductor, channel modulation may arise from electric-double-layer (EDL) formation (EGFET operation) \cite{comparacao_modo_FET_com_EGOFET}, or from electrochemical ion penetration into the semiconductor channel (OECT operation mode). Usually, the active layer in accumulation-mode OECTs is initially undoped \cite{EGTs_operation_modes_Magnus_berggren,Elton_EGT_2021, DOuglas_coutinho_2023_EGT_modes_operation, artigo_Helio_2025}, while depletion-mode OECTs are based on intrinsically doped materials such as PEDOT:PSS \cite{PEDOT_PSS_OECT, PEDOT_PSS_OECT, PEDOT_PSS_sensor_china, PEDOT_PSS_and_others_OECTs_Biscarini}.
\par Transient current responses are commonly interpreted using equivalent RC circuits, in which ionic motion is represented by capacitor charging and discharging processes characterized by one or more relaxation times \cite{model_Bernards_malliaras, sahika_guide_OECT, Transient_Response_OECTs_Zhao2024, gregorio_faria_2017, artigo_Helio_2025}. Within this framework, the drain-current modulation is assumed to be proportional to the charging (or discharging) of an effective capacitor associated with ionic motion \cite{model_Bernards_malliaras}, leading to the expression given by Eq.~(\ref{eq_charge_malliaras}):
\begin{equation}
    Q(t)=Q_{ss}[1-exp(-t/\tau)];
    \label{eq_charge_malliaras}
\end{equation}
where $Q_{ss}=C_d \Delta V$ corresponds to the steady-state charge stored in the equivalent capacitor, with $\Delta V$ being the potential drop across the electrolyte. The factor $\tau= C_d R_s$ is named as the transient time where $C_d$ represents a capacitance and $R_s$ the resistance of the transport in the electrolyte described in a model for OECT operating under depletion mode \cite{model_Bernards_malliaras}. Other studies have extended this approach by introducing double or multiple-exponential functions to account for the coexistence of multiple ionic transport processes \cite{gregorio_faria_2017, artigo_Helio_2025}.
\par In this work, we propose a phenomenological framework in which the transient operation of electrolyte-gated transistors is described through an effective gate voltage ($V_{\mathrm{G,eff}}$), representing the actual time-dependent electrical stimulus experienced by the semiconductor channel during ionic redistribution. Unlike previous transient models, which describe the drain-current response directly, the present approach introduces $V_{\mathrm{G,eff}}$ as an intermediate physical quantity linking ionic dynamics to electronic charge transport. The temporal evolution of $V_{\mathrm{G,eff}}$ is represented by either single- or double-exponential functions, allowing the model to capture the transient behavior observed in EGFETs, OECTs, and/or neuromorphic EGTs. The resulting $V_{\mathrm{G,eff}}(t)$ is incorporated into the conventional field-effect transistor (FET) transport equations operating under accumulation mode \cite{inbook_horowitz2010}, enabling transient drain currents to be described within the same charge-transport formalism used for conventional FETs. This framework provides a simple physical interpretation of transient current dynamics while naturally reproducing a broad range of experimental responses, including nonlinear behavior at low drain-source voltages in output curves, hysteresis in transfer curves, and pronounced current spikes arising from competing ionic relaxation processes.
\section{PHENOMENOLOGICAL MODEL BASED ON AN EFFECTIVE GATE VOLTAGE ($V_{\textrm {G,eff}}$)}
\subsection{Effective Gate Voltage ($V_{\textrm {G,eff}}$): The Physical Quantity Governing Transient Channel Modulation}
\label{secao_exponencial_simples}
\par The central hypothesis of this work is that the quantity governing channel modulation during transient operation is not the externally applied gate voltage $V_\textrm{{G}}$, but an effective gate voltage $V_\textrm{{G,eff}}$ arising from ionic relaxation. 
\par
\begin{figure}[h!]
    \centering
\includegraphics[width=0.95\columnwidth]{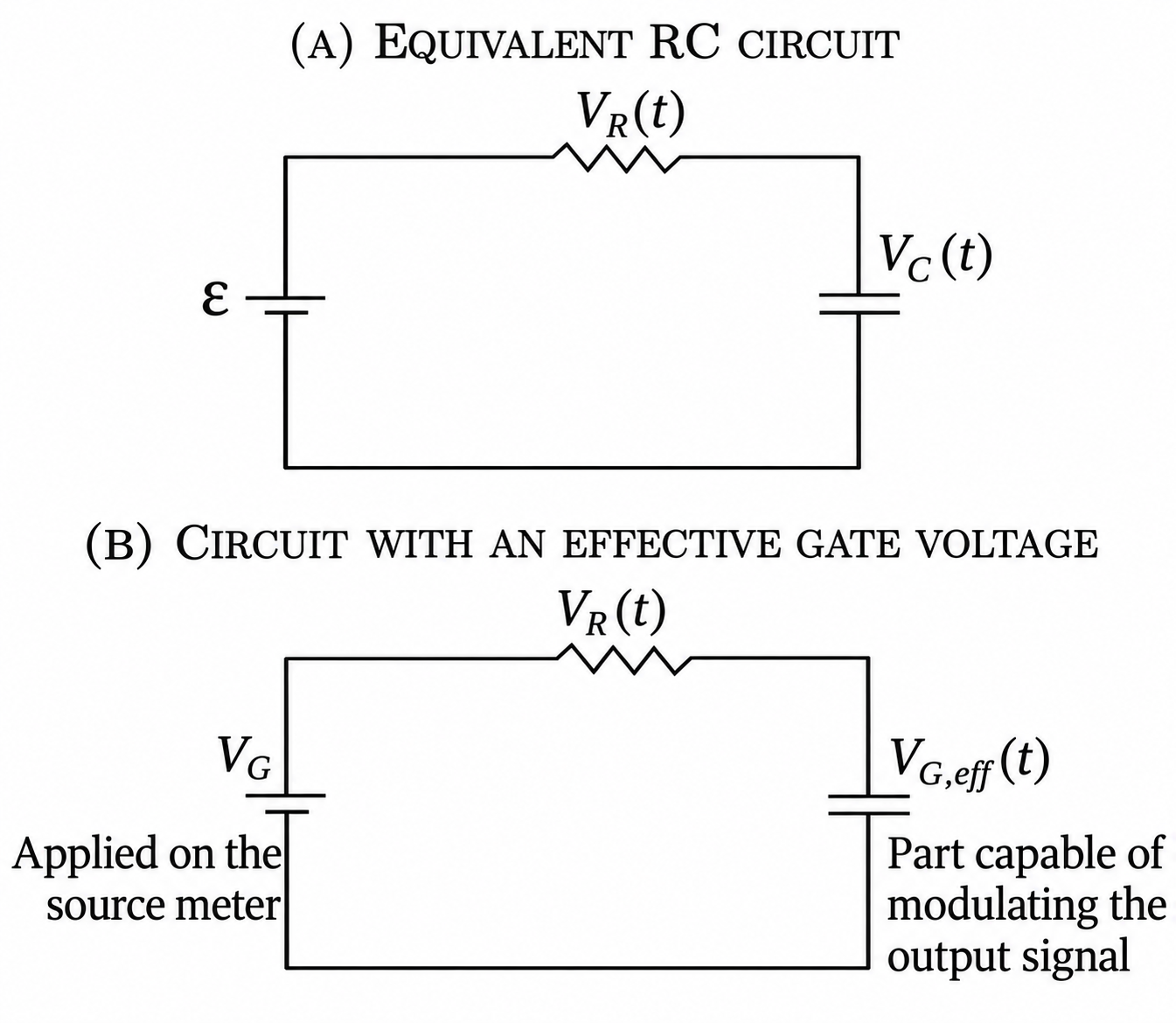}\\

    \caption{(a) RC circuit where $\epsilon$ is the electromotive force, $V_R$ the voltage on the resistor, $V_C$ is the voltage on the capacitor and $t$ is the time. (b) Equivalent circuit adapted to electrolyte-gated transistor physics where $V_G$ is the voltage applied to the source meter, $V_R$ the voltage on the resistor (R is the resistance of charges into the electrolyte) and, $V_\textrm{G,eff}$ is the effective gate voltage that promotes the modulation in EGTs. }
    \label{fig_RC_circuit}
\end{figure}

 Consider the RC circuit shown in Figure \ref{fig_RC_circuit}(a). During capacitor charging, the voltage across the capacitor evolves as
\begin{equation}
    V_C(t)=\epsilon (1- \exp^{-t/\tau})
    \label{equation_VC_for_RC_circuit}
\end{equation}
where: $\epsilon$ is a constant voltage applied to the circuit (electromotive force), $V_C$ is is the voltage on the capacitor (time dependent), $t$ is the time and $\tau$ is the transient time ($\tau=RC$). From an experimental standpoint, $\tau$ is strongly dependent on the interface formed between the semiconductor and the electrolyte.
\par Previous transient models for EGTs interpreted the capacitor charge $Q(t)$ as the quantity governing the transient drain current \cite{model_Bernards_malliaras}, where $Q=CV_C$. Rather than interpreting the transient response in terms of accumulated charge, here we propose that the voltage across the equivalent capacitor corresponds to the effective gate voltage ($V_\textrm{{G,eff}}$) acting on the semiconductor channel. This $V_\textrm{{G,eff}}$ corresponds to the fraction of the applied gate bias that effectively modulates the semiconductor channel and, consequently, controls the drain current. As the amount of charge $Q(t)$ increases/decreases, the $V_\textrm{{G,eff}}(t)$ has a proportional variation. The new equivalent circuit with this novelty is shown in Figure \ref{fig_RC_circuit}(b).
\par Unlike the externally applied gate voltage $V_\textrm{{G}}$, which is imposed by the source meter, $V_\textrm{{G,eff}}$ evolves according to the ionic redistribution within the device and therefore represents the actual time-dependent electrical bias experienced by the semiconductor channel. Depending on the operating regime, the accumulated charge responsible for $V_\textrm{{G,eff}}$ has different physical meanings. In EGFETs it corresponds to the charge stored in the electrical double layer, whereas in accumulation-mode OECTs it represents the charge redistribution associated with ionic doping of the semiconductor.
\par Based on the proposed circuit in Figure \ref{fig_RC_circuit}(b), the resulting effective gate voltage can therefore be described by charging and discharging functions, (\ref{eq_charging_capacitor}) and (\ref{eq_discharging_capacitor}), respectively:
\begin{equation}
    V_{G,\rm eff,C}(t)=V_G\, (1- \exp^{-t/\tau_C}), {\rm \, capacitor\, charging}
\label{eq_charging_capacitor}
\end{equation}
\begin{equation}
    V_{G,\rm eff,D}(t)=V_G \, \exp^{-t/ \tau_D}, {\rm \, capacitor\, discharging}
\label{eq_discharging_capacitor}
\end{equation}
where $V_G$ is the applied gate voltage by the source meter, $t$ is the time and $\tau=RC$ is the transient time response. Here there is a distinction for $\tau_C$ (transient time for capacitor charging) and $\tau_D$ (transient time for capacitor discharging), since these values may not be the same, depending on the microscopic properties of the semiconductor/electrolyte interface. When $t>>\tau$ ($t \geq 5\tau$), $V_\textrm{{G,eff}}(t)$ approaches the applied gate voltage ($V_G$), corresponding to steady-state channel modulation.
\subsection{Transient Drain Current Governed by the Effective Gate Voltage ($V_{\mathrm{G,eff}}$)}
\par Once $V_\textrm{{G,eff}}(t)$ has been established, it can be directly incorporated into the conventional FET charge-transport equations, which describe an FET operating in accumulation mode \cite{inbook_horowitz2010}. Since carrier accumulation in a field-effect transistor is governed by the gate voltage acting on the semiconductor channel, replacing $V_\textrm{G}$ with $V_\textrm{{G,eff}}(t)$ naturally extends the conventional FET equations to transient operation, preserving the original transport formalism \cite{inbook_horowitz2010}. No additional transport equations are required, since the transient behavior naturally emerges from the time dependence of $V_\textrm{{G,eff}}(t)$. Here, we first present the drain current in the saturation regime, valid for ($V_{DS} \geq V_\textrm{{G,eff}}-V_T$):
\begin{equation}
    I_{DS,sat}(t)=\frac{W}{2L}\mu C_i (V_\textrm{G,eff}(t)-V_T)^2;  \label{eq_eff_currentEGT_saturation_regime}
\end{equation}
where $W$ and $L$ are the channel width and length, respectively, $\mu$ is the field effect mobility, $C_i$ is the capacitance per unit area and $V_T$ is the threshold voltage. This equation is used to describe charge transport in EGTs by assuming constant values for the charge-carrier mobility, $\mu$ and for gate capacitance $C_i$ as in a FET. Even when the device operates in the OECT regime, no volumetric capacitance is introduced, unlike in specific OECT models \cite{model_Bernards_malliaras}. This simplification does not compromise the phenomenological description because both electrostatically induced charges and charges generated by ionic doping are incorporated into the effective gate voltage, $V_\textrm{{G,eff}}$, through the accumulated charge $Q$. Therefore, from a phenomenological perspective, no information is lost. Consequently, the proposed model does not distinguish between field-effect modulation and electrochemical doping at the microscopic level. Instead, it describes the transient electrical response in terms of macroscopic measurable quantities, regardless of the underlying modulation mechanism.
\par If the analysis occurs into the  range ($V_{DS} < V_\textrm{G,eff}-V_T$), the equation for the linear regime \cite{inbook_horowitz2010} is given by:
\begin{equation}
     I_\mathrm{DS,lin}(t)=\frac{W}{L}\mu C_i \left(V_{\textrm{G,eff}}(t)-V_T-\frac{V_{DS}}{2}\right)V_{DS};  \label{eq_currentEGT_linear_regime}
\end{equation}
where $V_{DS}$ is the voltage applied to the drain (with grounded source). 
\par
\begin{figure}[hbt]
    \centering
    \includegraphics[width=0.8\linewidth]{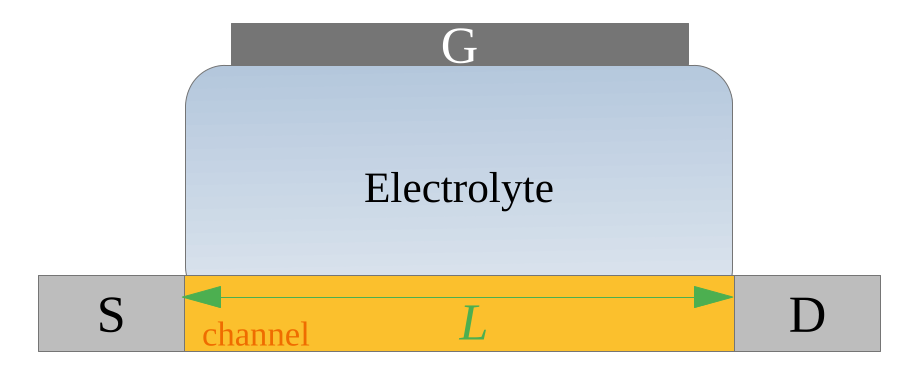}
    \includegraphics[width=0.8\linewidth]{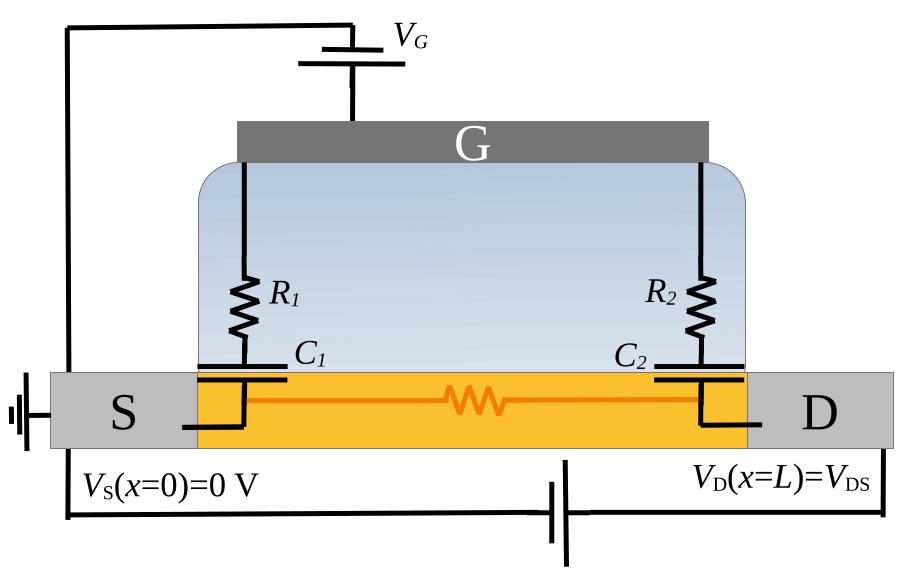}
    \includegraphics[width=1\linewidth]{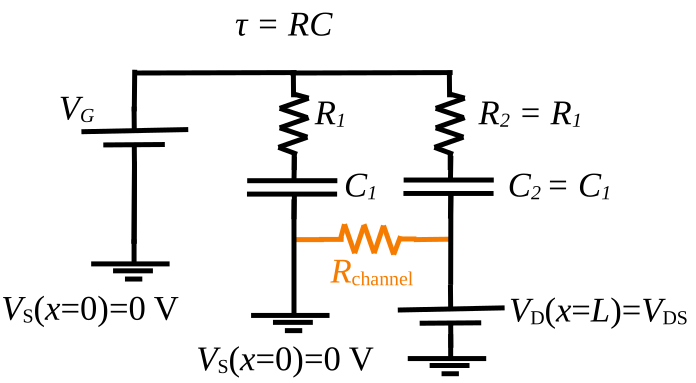}
    \caption{(a) Electrolyte gated-transistor (EGT) with bottom contact and top gate architecture, where $L$ is the channel length. (b) Equivalent circuit into the EGT structure where $C_1=C_2$ and $R_1=R_2$. (c) Equivalent circuit with two parallel RC circuit (one on the source and other on the drain), representing a simplified situation of a sequence of parallel RC circuits along the entire channel.}
    \label{fig_EGT_and_Circuit}
\end{figure}

 To provide a more realistic representation of the proposed model, Figure \ref{fig_EGT_and_Circuit}(a) illustrates a typical electrolyte-gated transistor (EGT), highlighting the channel length ($L$), and the three electrodes source (S), drain (D) and gate (G). Figure \ref{fig_EGT_and_Circuit}(b)  presents an equivalent circuit along the EGT structure with two parallel RC branches, providing a simplified description of the distributed ionic dynamics occurring along the channel. Similar sets of parallel RC circuits have already been described by \citeauthor{lussem_model_transient_resposne}. The capacitor charge represents the charge modulation in the channel. In Figure \ref{fig_EGT_and_Circuit}(b), one RC circuit is on the source electrode (ground) and the other on the drain, and this model considers that $V_{\mathrm{G,eff}}$ is the macroscopic quantification of the two (or more) RC circuits. Figure \ref{fig_EGT_and_Circuit}(c) represents the equivalent circuit together with the channel path where ($I_{\mathrm{DS}}$) can flow. The mathematical current flow is described based on equations (\ref{eq_eff_currentEGT_saturation_regime}) and/or (\ref{eq_currentEGT_linear_regime}) based on \citeauthor{inbook_horowitz2010} model \cite{inbook_horowitz2010}.  
\par The transient current is therefore interpreted as a direct consequence of the temporal evolution of the $V_{\mathrm{G,eff}}$ rather than as an independent empirical response. This provides a unified physical framework linking ionic relaxation to electronic charge transport.
\subsection{EDL Formation and/or Ion Doping Response Described by Two Transient Time Constants — \\Double exponential function}
\label{secao_exponencial_dupla_cc}
\par A single-exponential description is adequate when one dominant ionic relaxation process governs the transient response. However, many EGTs exhibit double or multiple characteristic times associated with different ionic mechanisms, requiring a more general description of $V_{\mathrm{G,eff}}$. These characteristic times may arise from distinct ionic processes, including EDL charging, ion penetration into the semiconductor, or competing between two cations (or two anions) dynamics. For these cases, the voltage $V_{G,\rm eff,}$ can depict a behavior proportional to a double exponential, as shown in equations ( \ref{eq_double_CC}) and (\ref{eq_double_DD}), respectively, for the equivalence of charge and discharge:
\begin{equation}
    V_\mathrm{G,eff,C}=V_G [f_\mathrm{C,1} (1-\exp^{(-t/\tau_\mathrm{C,1})})+f_\mathrm{C,2} (1-\exp^{(-t/\tau_\mathrm{C,2})})],
    \label{eq_double_CC}
\end{equation}
\begin{equation}
    V_\mathrm{G,eff,D}=V_G [f_\mathrm{D,1} \exp^{(-t/\tau_\mathrm{D,1})}+f_\mathrm{D,2} \exp^{(-t/\tau_\mathrm{D,2})}],
      \label{eq_double_DD}
\end{equation}
where $f$ represents the relative weight of each exponential term, with $f_C$ and $f_D$ corresponding to the charging and discharging processes, respectively. So $f_{C,1}$ represents one of the charge process profiles and $f_{C,2}$ the second (and an equivalent description for the two discharge factors $f_D$). E.g. $f_{C,1}=f_{C,2}=0.5$, it means that both exponential terms in equation (\ref{eq_double_CC}) have equivalent contributions of $50\%$. A similar concept involving the relative contribution of different
modulation processes has previously been reported in the literature
\cite{artigo_Helio_2025}, in connection with a transition current
($I_t$). In the literature
\cite{artigo_Helio_2025}, this characteristic current approximately marks the transition
from a regime dominated by electric double-layer (EDL) modulation
to one governed by slower ionic processes, as observed in the
investigated EGT by \citeauthor{artigo_Helio_2025} \cite{artigo_Helio_2025}.
\par
\begin{figure}[hbt]
    \centering
    \includegraphics[width=1\linewidth]{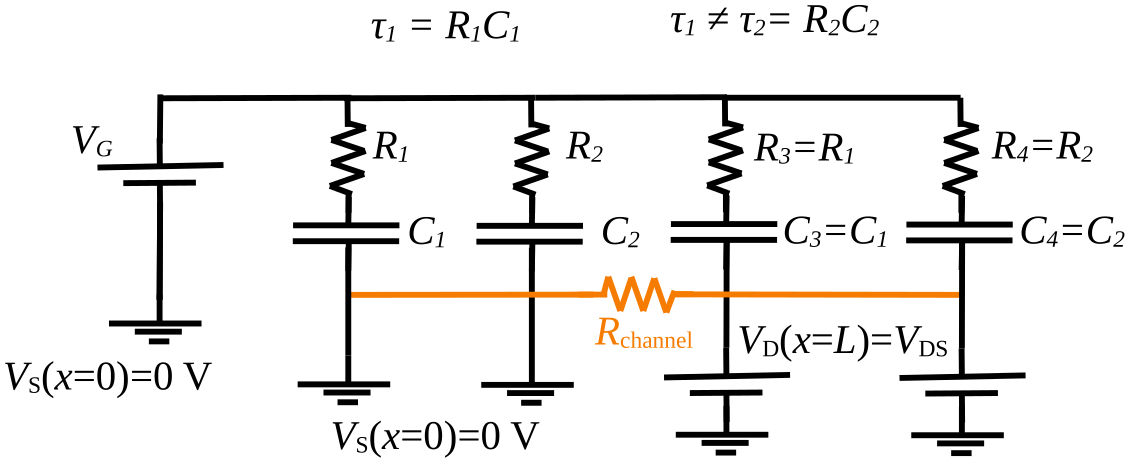}
    \caption{Equivalent circuit with two different transient times ($\tau_1 \neq \tau_2$) representing a situation where the $V_{\mathrm{G,eff}}$ is dependent of a double exponential function with two charging terms (or two discharging terms) competing.}
    \label{fig_equivalente_RC_double_CC}
\end{figure}

 Figure \ref{fig_equivalente_RC_double_CC} depicts such a situation showing four RC parallel circuits, two on the source electrode (grounded) and two on drain electrode (on $V_{\mathrm{DS}} \neq 0$). 
In the equivalent circuit $C_1=C_3$ and $R_1=R_3$, depicting the same transient time ($\tau_1=\tau_3$) independent of the channel position. In the same equivalent circuit there are $C_2=C_4$ and $R_2=R_4$, but with $\tau_1 \neq \tau_2$. The two characteristic times do not necessarily correspond to specific microscopic mechanisms. Rather, they phenomenologically describe two dominant relaxation contributions to the transient modulation of the channel, without uniquely identifying their microscopic origins. For example, the two characteristic times could reflect the dynamics of distinct ionic species, whose mobilities and interactions with the semiconductor or electrolyte may differ. Alternatively, they could be associated with processes such as electrical double-layer formation and slower ionic redistribution or diffusion. These interpretations are not mutually exclusive. The model thus offers possible phenomenological interpretations, while identifying the physical origin of each $\tau$ would require additional experimental investigation specific to the EGT under study.
\subsection{\label{section_double_CD} Double-Exponential Effective Gate Voltage Based on Cation and Anion Dynamics}
\label{secao_exponencial_dupla_cd}
\par In this part of the model, $V_{\mathrm{G,eff}}$ is again described by a double-exponential function, but the two characteristic times are now associated with the distinct dynamics of cations and anions.
\par
\begin{figure}[h]
    \centering
    \includegraphics[width=0.8\linewidth]{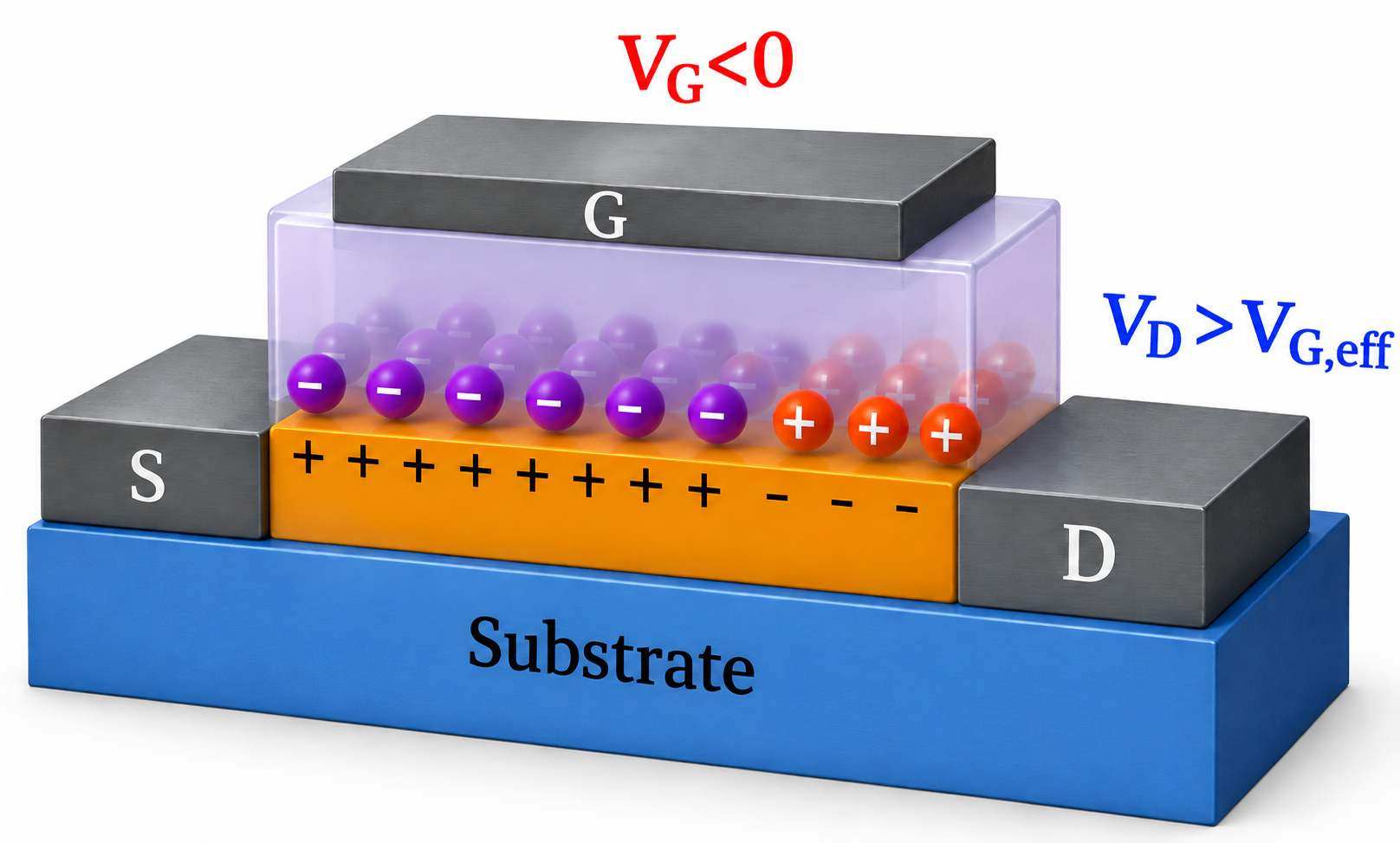}
    \caption{Illustration of an EGT operating as an EGFET under saturation mode, with an accumulation layer and a depletion layer along the channel.}
    \label{fig_EGT_modo_saturacao}
\end{figure}

 From the FET's model \cite{inbook_horowitz2010}, the modulation that occurs at dielectric/semiconductor interface under saturation regime is a consequence of the formation of: an accumulation layer that goes from the source electrode (grounded) to the pinch-off point, and a depletion layer from the pinch-off point to the drain electrode. In FETs, these layers are formed instantaneously due to the rapid electrostatic doping response, but this response may not be as fast in EGTs. Thus, bringing this information into an equivalence for a p-type EGT, there will be an equivalent accumulation region in the channel as a consequence of the anions at the interface (from source up to the pinch-off point), and a region equivalent to the depletion layer with cations at the interface (see Figure \ref{fig_EGT_modo_saturacao}). Figure \ref{fig_EGT_modo_saturacao} illustrates only the case of EDL formation at the interface. However, this interpretation may also be extended to an OECT, where a similar reversal of the interfacial electric field could occur, with one region modulated by cations and another by anions that have permeated into the channel. The region with anions is equivalent to the capacitor charging term in the effective gate voltage equation (since it induces majorities charges into our example of an p-type EGT), while the region with cations is equivalent to the capacitor charging with opposite charge (for an p-type EGT, it means electrons at the interface). 
\par If the movement time (the time response, $\tau$) of cations and anions to form the layers is not the same for both ions, the resulting dynamics of the formation of this layer may be nontrivial. For this described situation, the equations are given by:
\begin{equation}
    V_\mathrm{G,eff,C}=V_G [f_C (1-\exp^{(-t/\tau_C)})-f_D (1-\exp^{(-t/\tau_D)})]
    \label{eq_double_CD_charging}
\end{equation}
\begin{equation}
    V_\mathrm{G,eff,D}=V_G [f_D \exp^{(-t/\tau_D)}-f_C \exp^{(-t/\tau_C)}]
    \label{eq_double_CD_discharging}
\end{equation}
\par The equations (\ref{eq_double_CD_charging}) and (\ref{eq_double_CD_discharging}) have a appropriate boundary conditions if it is considered that both weight factors, $f_C$ and $f_D$, contribute equally with $50\%$. In this case the factors $f_C=1.5$ and $f_D=0.5$, and $f_D=1.5$ and $f_C=0.5$ into equations (\ref{eq_double_CD_charging}) and (\ref{eq_double_CD_discharging}), respectively. The negative signal of the second term in each equation means that minority charges are being introduced/added into the channel (opposite mathematical symbol for an opposite charge).
\par
\begin{figure}[hbt]
    \centering
    \includegraphics[width=1\linewidth]{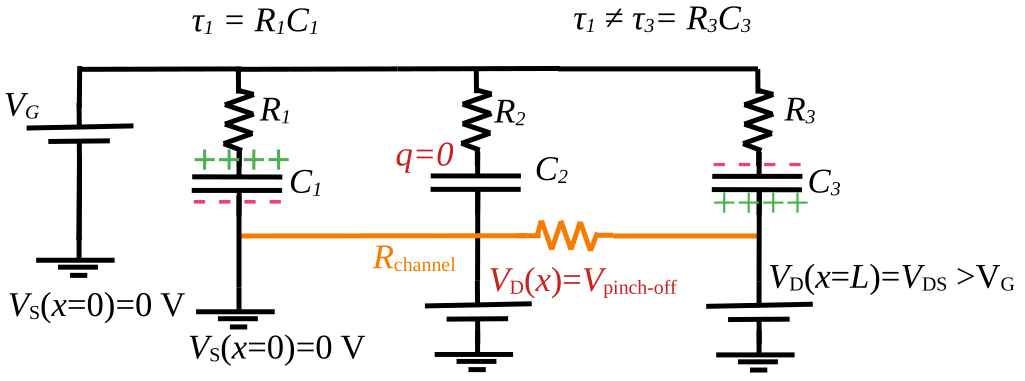}
    \caption{Equivalent circuit model with three parallel RC circuits elements, describing charge carriers distribution equivalent to that occurring on EGTs/FETs  saturati
    on regime. The $R_1C_1$ circuit is at the source (ground, $V_S(x=0)=0\,\mathrm{V}$). The $R_2C_2$ circuit is under the pinch-off condition ($V_{DS}=V_G-V_T$) whose charge on capacitor is zero. The $R_3C_3$ circuit is at the drain electrode (with $V_D(x=L)=V_{DS} > V_G$).}
    \label{fig_eq_circuit_pinch_off}
\end{figure}

 An equivalent circuit model that describes this phenomenon is shown in Figure \ref{fig_eq_circuit_pinch_off}, where the first $R_1C_1$ circuit is at the source (ground, $V_S(x=0)=0\,\mathrm{V}$), the $R_2C_2$ circuit is under the pinch-off condition ($V_{DS}=V_{\mathrm{G,eff}}-V_T$) whose charge on capacitor is zero,
and the $R_3C_3$ circuit is at the drain electrode (with $V_D(x=L)=V_{DS} > V_G$). This condition causes the charges on $C_1$ and $C_3$ to create an opposing distribution, while the charge on $C_2$ is zero. That is also equivalent to an EGT charge carriers distribution at the interface operating under a saturation regime with the pinch-off position into the channel. In general, it is worth noting the presence of two characteristic time scales in the transient response if $\tau_1=R_1C_1$ and $\tau_3=R_3C_3$ with $\tau_1 \neq \tau_3$. In case of $\tau_1 = \tau_3$, the equations (\ref{eq_double_CD_charging}) and (\ref{eq_double_CD_discharging}) return to a simple exponential profile.
\par When the characteristic times of cations and anions differ significantly, the temporal evolution of $V_{\mathrm{G,eff}}$ becomes non-monotonic, leading naturally to transient current overshoots (spikes) after substitution into the FET transport equations. Therefore, spike-like responses do not require additional transport mechanisms but emerge directly from the competition between the two ionic relaxation processes.
\par Finally, within the proposed framework, different transient responses, including monotonic charging, delayed saturation, and spike-like currents can all be interpreted as particular cases of the same Effective Gate Voltage formalism, differing only in the relative amplitudes and relaxation times of cation and anion dynamics.
\section{Results}
\par The following sections present simulation results exploring the three $V_{\mathrm{G,eff}}$ formulations described in Sections \ref{secao_exponencial_simples}, \ref{secao_exponencial_dupla_cc} and \ref{secao_exponencial_dupla_cd}, through typical EGT electrical characterization curves: transient responses ($I_{\mathrm{DS}}$ versus $t$, at constant $V_{\mathrm{DS}}$ and under square-wave $V_{\mathrm{G}}$ excitation), output curves ($I_{\mathrm{DS}}$ versus $V_{\mathrm{DS}}$), and transfer curves ($I_{\mathrm{DS}}$ versus $V_{\mathrm{G}}$).
\subsection{Transient Evolution of $V_\mathrm{G,eff}$ with a Single Characteristic Time}
\par
\begin{figure}[h!]
    \centering
    \includegraphics[width=0.49\linewidth]{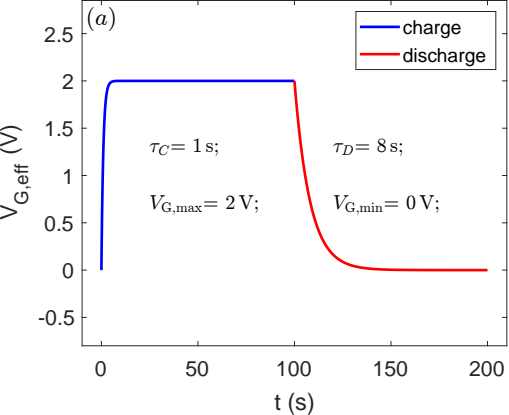}
     \includegraphics[width=0.49\linewidth]{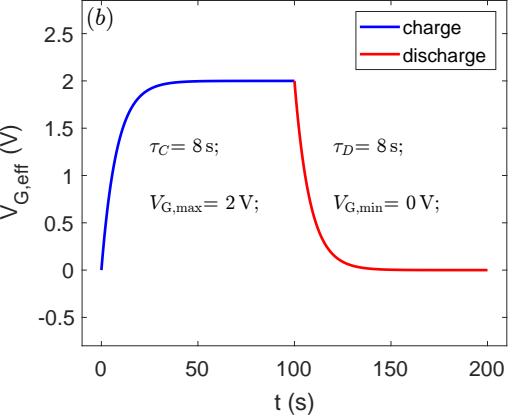}
    \includegraphics[width=0.49\linewidth]{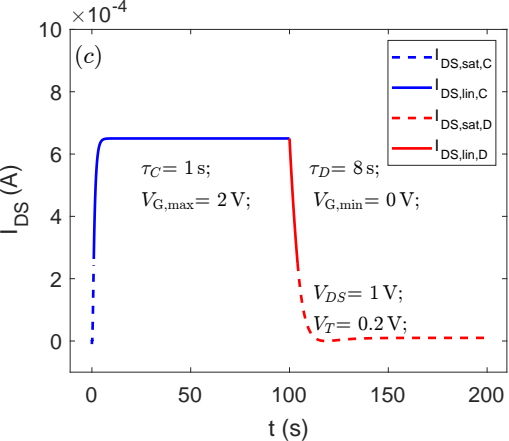}
       \includegraphics[width=0.49\linewidth]{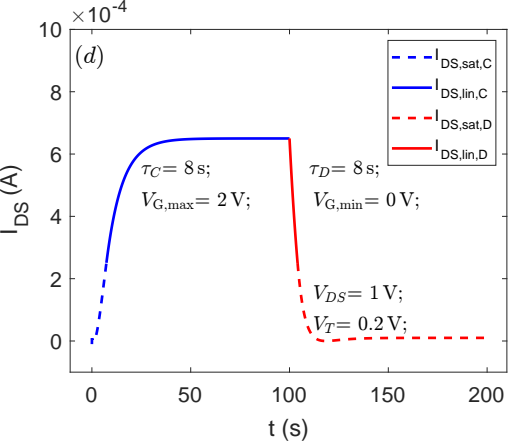}
    \includegraphics[width=0.49\linewidth]{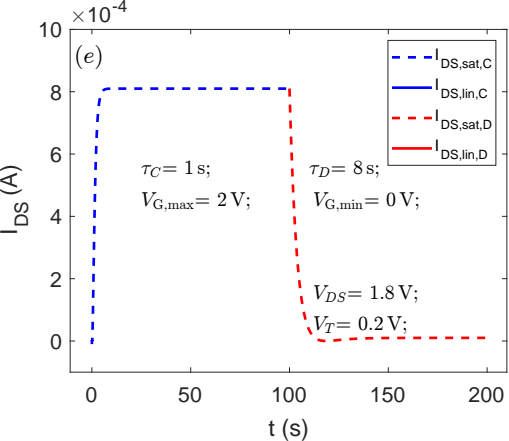}
       \includegraphics[width=0.49\linewidth]{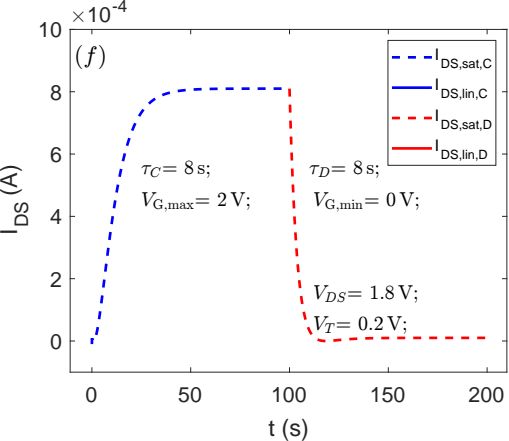}
       \caption{(a-b) $V_{\mathrm{G,eff}} (t)$ dependent on a simple exponential function: Simulated curves based equation (\ref{eq_charging_capacitor}) and (\ref{eq_discharging_capacitor}). (c-f) Simulated curves based equation (\ref{eq_currentEGT_linear_regime}) and (\ref{eq_eff_currentEGT_saturation_regime}) for transient current as a function of the time. Common parameters used in the simulation: $V_G$ is pulsed between zero and $2\,\mathrm{V}$; the product of $(W/L)\mu C_i=5\times 10^{-4}$ and $V_{T}=0.2\,\mathrm{V}$. (c-d) $V_{DS}=1.0\,\mathrm{V}$ and (e-f) $V_{DS}=1.8\,\mathrm{V}$.}
    \label{fig:simple_exponential}
\end{figure}

 Before considering more complex ionic dynamics, the proposed framework is first evaluated for the simplest case of a single characteristic relaxation process. This analysis establishes the physical role of $V_{\mathrm{G,eff}}$ and serves as the reference for the subsequent double-exponential model. Figure \ref{fig:simple_exponential} shows the transient curves illustrating the temporal evolution of the effective gate voltage predicted by the proposed single-exponential model. As expected for a first-order ionic relaxation process, $V_{\mathrm{G,eff}}$ approaches the applied gate voltage asymptotically with a characteristic time $\tau$. The blue lines represent the equivalent of the charging capacitor, and the red lines the discharging capacitor profile. The square wave on $V_G$ is pulsed between zero and $2\,\mathrm{V}$. The transient time values used ($\tau$) are shown in each graph.
Here, the main novel analysis is related to the profile of the effective gate voltage as a function of $t$ (Figure \ref{fig:simple_exponential}(a-b)) where it is possible to quantify, e.g., the delay time between a gate voltage applied on the source meter (between zero to $2.0\,\mathrm{V}$) and the effective gate voltage that modulates the output signal in the EGT.
\par Figure \ref{fig:simple_exponential}(b-f) shows the transient current ($I_{DS}(t)$) as a function of the time based on the equation (\ref{eq_eff_currentEGT_saturation_regime}) (dashed lines - saturation regime), and equation (\ref{eq_currentEGT_linear_regime}) (solid lines - linear regime), both dependent on the $V_{\mathrm{G,eff}}$ conditions from Figure \ref{fig:simple_exponential}(a-b). In this simulation, the values of the following parameters were considered: the product of $(W/L)\mu C_i=5\times 10^{-4}$ and $V_{T}=0.2\,\mathrm{V}$. Graphs from Figure \ref{fig:simple_exponential}(c-d) were performed using $V_{DS}=1.0\,\mathrm{V}$ which results in a transition from saturation to linear regime, while Figure \ref{fig:simple_exponential}(e-f) used $V_{DS}=1.8\,\mathrm{V}$, ensuring that only the saturation regime appears.  Based on what is observed in traditional FETs behavior \cite{inbook_horowitz2010}, when $V_G=2.0\,\mathrm{V}$ is pulsed and $V_{DS}=1.0\,\mathrm{V}$, it is expected that the linear regime is observed instantaneously. However, since the transient time is taken into account in this analysis, one region at the beginning of the $I_{DS}$ curve illustrates the saturation regime (dashed lines) and then transitions to the linear regime (solid line) (see Figure \ref{fig:simple_exponential}(c-d)). 
\par It is important to emphasize that the apparent double-exponential shape observed at the beginning of the transient current in Figure \ref{fig:simple_exponential}(d and f), is not a consequence of multiple ionic processes. Instead, it originates from the nonlinear relationship between the drain current and the effective gate voltage in the saturation regime. Thus, even a single-exponential evolution of $V_{\mathrm{G,eff}}$ can generate a transient current with a more pronounced initial curvature. 
\par
\begin{figure}[h]
    \centering
    \includegraphics[width=0.49\linewidth]{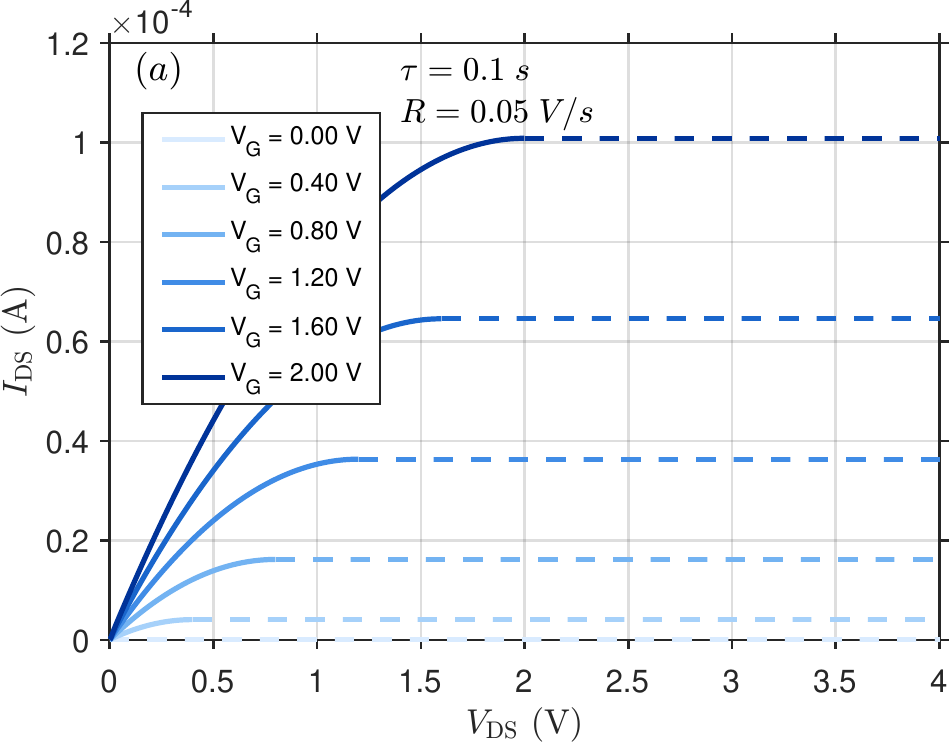}
\includegraphics[width=0.49\linewidth]{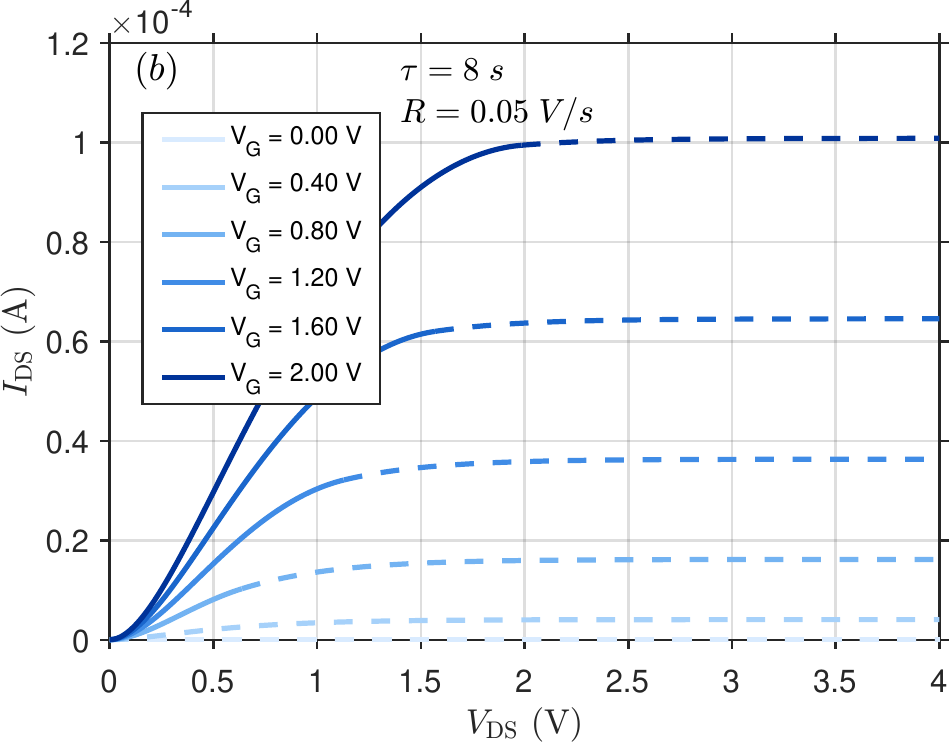}
    \includegraphics[width=0.5\linewidth]{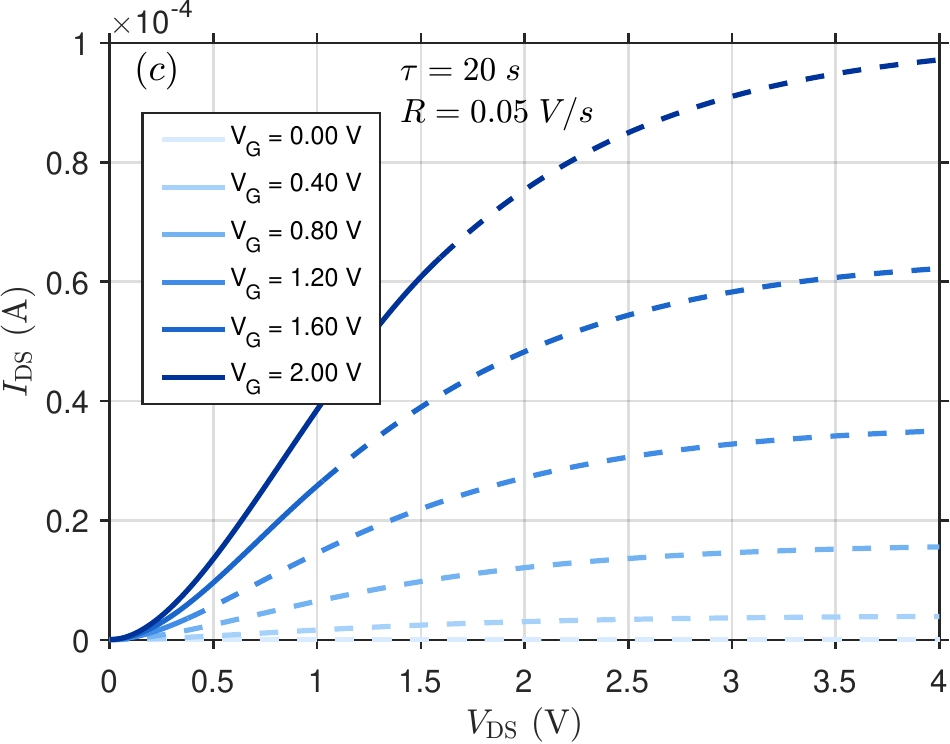}
    \caption{Output curves for an EGT in which $V_{\mathrm{G,eff}}$ is described by a single-exponential function. Solid lines correspond to the linear regime, while dashed lines indicate the saturation regime.}
\label{fig:saida_exp_simples}
\end{figure}

 The influence of $V_{\mathrm{G,eff}}$ based on a single-exponential temporal function (eq. (\ref{eq_charging_capacitor})), on the output curves of the EGT was also investigated and shown in Figure \ref{fig:saida_exp_simples}. The fixed parameters for all the output curves were: the product of $(W/L)\mu C_i=5\times 10^{-4}$, $V_{T}=0.0\,\mathrm{V}$, scan rate $R = 0.05 \,\mathrm{V/s}$ and gate and drain voltages indicated in the graphs. Three different values of transient time constant ($\tau$) were considered in the expression for $V_{\mathrm{G,eff}}$, separately, resulting in markedly different output curves. Solid lines represent the linear regime, whereas dashed lines represent the saturation regime. In Figure \ref{fig:saida_exp_simples}(a), $\tau = 0.1\,\mathrm{s}$ was used. Since this value is relatively small, the output characteristics closely resemble those of a conventional FET, with well-defined linear and saturation regimes. In Figure \ref{fig:saida_exp_simples}(b), for $\tau = 8.0\,\mathrm{s}$, the output curve deviates from the conventional linear behavior at low values of $V_{\mathrm{DS}}$, exhibiting a slight curvature near the onset of the sweep. This feature is often attributed to non-ohmic contacts in FETs \cite{inbook_horowitz2010,resistencia_contato_OFET_and_oxideTFT_2015,resistencia_contato_OFET_2019}. However, the present model demonstrates that this behavior can arise instead from the temporal dependence of $V_{\mathrm{G,eff}}$ in EGTs. In Figure \ref{fig:saida_exp_simples}(c), for $\tau = 20.0\,\mathrm{s}$, in addition to the deviation at low $V_{\mathrm{DS}}$, the saturation regime exhibits a gradual increase in the drain current. This occurs even when the condition $V_{\mathrm{DS}} \geq V_{\mathrm{G,eff}} - V_{\mathrm{T}}$ is satisfied, because $V_{\mathrm{G,eff}}$ has not yet reached the applied gate voltage on the source meter, $V_{\mathrm{G}}$.
\par From an experimental standpoint, a common practice is to use a measurement protocol to obtain the output curves on steady-state that, provided it is explicitly reported in the work, is generally considered an acceptable approach. In this procedure, the software controlling the measurement applies a gate voltage, $V_{\mathrm{G}}$, and then introduces a \textit{hold} period before data acquisition begins, allowing the system to stabilize for a few/some seconds. This gives $V_{\mathrm{G,eff}}$ sufficient time to approach the applied gate voltage, $V_{\mathrm{G}}$, so that the atypical output characteristics shown in Fig.\ref{fig:saida_exp_simples}(b-c) do not appear, and the curve profile instead resembles that shown in Fig.\ref{fig:saida_exp_simples}(a).
\par
\begin{figure}[hbt]
    \centering
    \includegraphics[width=0.47\linewidth]{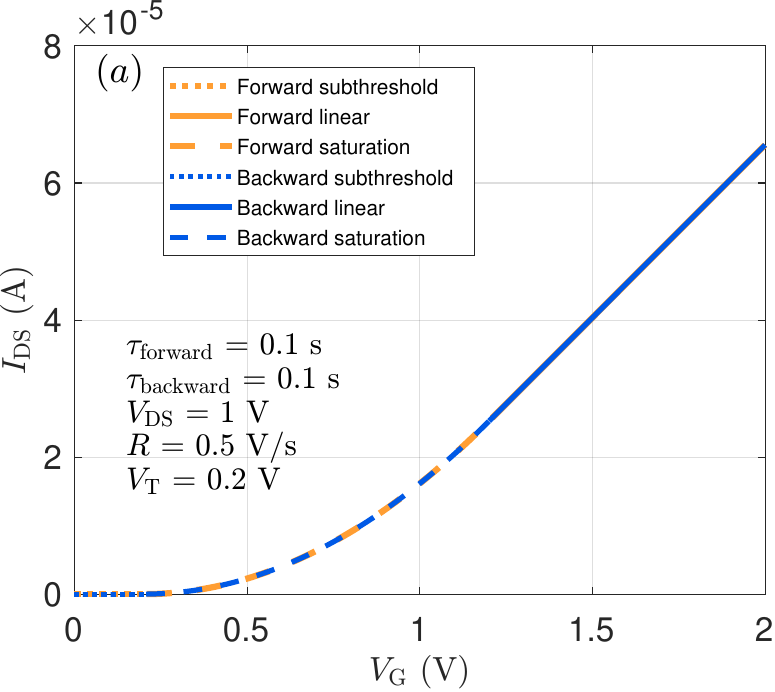}
    \includegraphics[width=0.51\linewidth]{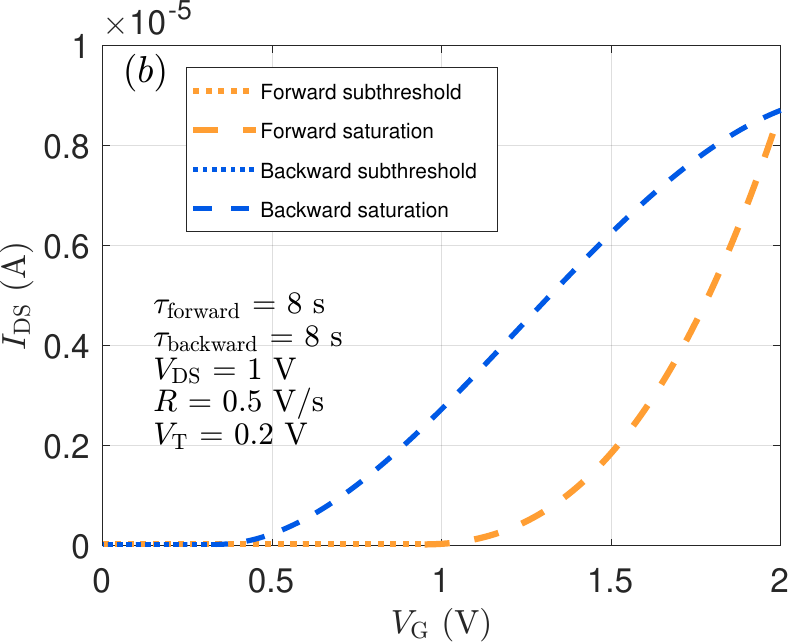}
    \includegraphics[width=0.49\linewidth]{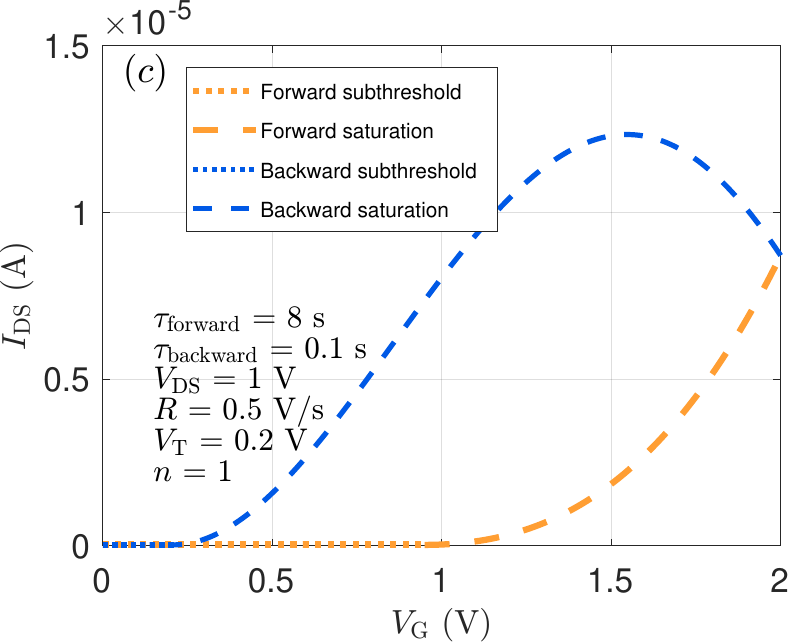}
    \includegraphics[width=0.49\linewidth]{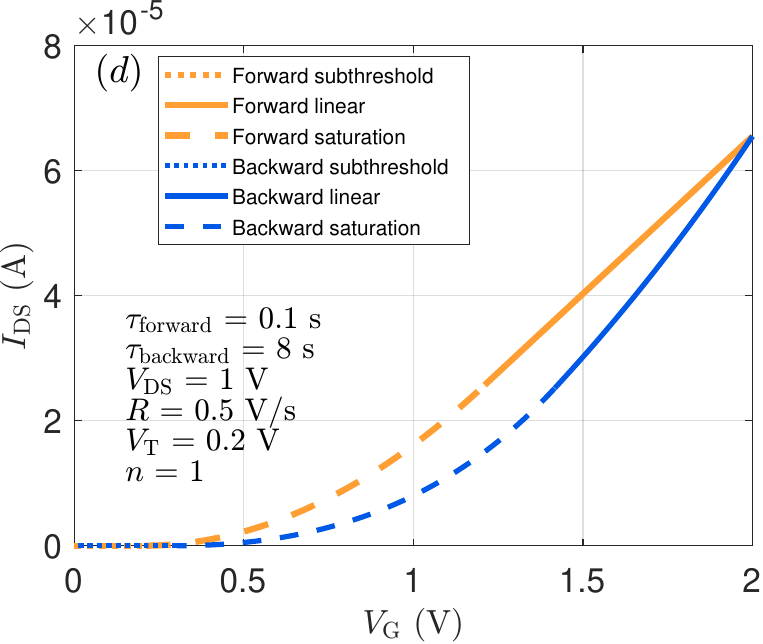}
    \caption{Cyclic transfer curves, considering that the forward and backward sweeps have a dependence on $V_{\mathrm{G,eff}}$ given by Eq.~(\ref{eq_charging_capacitor}), since during the forward (orange lines) and backward (blue lines) sweep there is no electric field reversal and both operate under a charging condition. The different results correspond to different combinations of transient times for the forward and backward sweeps.}
    \label{fig:transf}
\end{figure}

 However, for the transfer curves, in which $V_{\mathrm{G}}$ is swept, this procedure cannot be applied in the same way. Consequently, the temporal dependence becomes relevant and can be observed, for example, through hysteresis in cyclic measurements. We simulated these situations on the cyclic transfer curves under some specific conditions and the results are shown in Figure \ref{fig:transf}. The common used parameters were: $(W/L)\mu C_i=5\times 10^{-4}$ and $V_{T}=0.2\,\mathrm{V}$ for all transfer curves. Parameters that changed among the simulated curves are shown in the graphs. One important condition to be explained is that the same $V_{\mathrm{G,eff}}$ equation (Eq. \ref{eq_charging_capacitor}) was used for both the forward and backward sweeps, since the electric field at the interface does not reverse its direction when its magnitude increases or decreases during the positive $V_{\mathrm{G}}$ sweep with increasing and decreasing intensity. The electric field is reversed only when the polarity of the $V_G$ bias is reversed, a condition not addressed in the transfer curve, since the model describes only accumulation mode. Under this initial condition, the first scenario illustrated in Fig.\ref{fig:transf}(a) is obtained, with $\tau = 0.1\,\mathrm{s}$ for both the forward and backward sweeps. Since $\tau$ is relatively small intensity, the resulting transfer curve, similarly to the output curve, closely resemble those of a conventional FET without hysteresis, owing to the fast response time of the system. Note that a voltage $V_T = 0.2\,\mathrm{V}$ was assumed in the simulation, and that subthreshold voltage region ($V_{\mathrm{G,eff}}<V_T$) is illustrated in the graph by a dotted line considering an off-current of $3\times 10^{-8}\,\mathrm{A}$. Since in Fig.\ref{fig:transf}(a) the transfer curve is measured under steady-state conditions, the value of $V_T$ in the curve is the same as that used in the simulation.
\par On the other hand, when the value $\tau = 8\,\mathrm{s}$ is used in the forward and backward sweep, a relevant counterclockwise hysteresis appears in the transfer curve (see Fig.\ref{fig:transf}(b)). In this case, the voltage $V_T$ in the forward sweep, despite the value $V_T = 0.2\,\mathrm{V}$ that was used in the simulation, is much larger, with a value of approximately $0.9\,\mathrm{V}$. This difference arises because the system is being probed and measured out of the steady state. The curve returns with a higher intensity, since in the forward and backward sweep there is an equivalent of a charging capacitor, and the delay of this charge movement in generating $V_{\mathrm{G,eff}}$ manifests itself in the counterclockwise profile. Finally, this model is capable of showing the hysteresis commonly observed in EGTs dependents on the transient time ($\tau$). Moreover, for these parameters the curve does not reach the linear regime and only the saturation regime (dashed lines) is observed. Clearly, if the value of the scan rate ($R$) varies, the curve profile will also vary and, e.g., potentially even returning to the linear regime.
\par In another situation, it was considered that the transient times of the forward and backward sweeps are not equal. In a first test, it was assumed that the forward sweep is the slowest, with $\tau_{\mathrm{forward}} = 8.0\,\mathrm{s}$, and the backward sweep with $\tau_{\mathrm{backward}} = 0.1\,\mathrm{s}$ (see Fig.\ref{fig:transf}(c)). However, a boundary condition must be introduced into this formulation because, as is physical, the system does not abruptly transition between values of $\tau$. For this purpose, a condition based on a power-law-type equation, described in Eq.~(\ref{eq_power_law}) below, was implemented.
\begin{equation}
\begin{aligned}
V_{\mathrm{G,eff}}^{\mathrm{back}}
=
\left(\frac{V_{\mathrm{G}}(t)}{V_{\mathrm{G,max}}}\right)^n
V_{\mathrm{G}}(t)
\left[
1-\exp\left(
-\frac{2V_{\mathrm{G,max}}-V_{\mathrm{G}}(t)}
{\mathrm{R}\,\tau_{\mathrm{forward}}}
\right)
\right]
\\[6pt]
+
\left[
1-\left(\frac{V_{\mathrm{G}}(t)}{V_{\mathrm{G,max}}}\right)^n
\right]
V_{\mathrm{G}}(t)
\left[
1-\exp\left(
-\frac{2V_{\mathrm{G,max}}-V_{\mathrm{G}}(t)}
{\mathrm{R}\,\tau_{\mathrm{backward}}}
\right)
\right].
\end{aligned}
\label{eq_power_law}
\end{equation}
where $V_{\mathrm{G}}(t)$ is the sweeping gate voltage, $V_{\mathrm{G,max}}$ is the maximum intensity gate voltage to be applied on the source meter, $R$ is the scan rate and  $n$ is the exponent of the power-law function that indicates how fast the transition from $\tau_{\mathrm{forward}}$ and $\tau_{\mathrm{backward}}$ occurs. 

\par As shown in Figure \ref{fig:transf}(c), the forward sweep of the curve is exactly the same as that in the plot of Fig.~\ref{fig:transf}(b), since it uses the same parameters. However, in the backward sweep using eq. (\ref{eq_power_law}), with $n=1$, $\tau_{\mathrm{forward}} = 8.0\,\mathrm{s}$ and $\tau_{\mathrm{backward}} = 0.1\,\mathrm{s}$, there is a relevant increase in current intensity even when the magnitude of $V_G$ begins to decrease. The maximum current does not occur at the highest intensity of $V_G$, but rather when the intensity is already being swept downwards. Some works in the literature refer to this effect, and/or with similar conditions in EGOFETs and/or OECTs, as a negative resistance \cite{negative_resistance_nature_2024, negative_resistance_Bisquert_OECT}, which here has a direct analogy explained by the response time transitioning to a much smaller value. It is important to emphasize that even when the magnitude of $V_G$ swept downwards, the electric field that modulates the channel does not reverse direction (at the interface or in the channel), and the same equation for $V_{\mathrm{G,eff}}$ is used to forward and backward sweeps, giving rise to this current increase, which reaches a maximum point during the backward sweep. In this graph, similar to Figure \ref{fig:transf}(b), only the subthreshold and saturation regimes are observed, without reaching the linear regime.
\par Finally, the transfer curve was simulated for the case where $\tau_{\mathrm{forward}} = 0.1\,\mathrm{s}$ and $\tau_{\mathrm{backward}} = 8.0\,\mathrm{s}$, yielding a transfer curve with reduced hysteresis, now in the clockwise direction (see Figure \ref{fig:transf}(d)). Note that in the forward sweep the current passes through the subthreshold, saturation, and linear regimes for the used simulated parameters. The transition between the saturation and linear regimes occurs in the forward sweep close to the value expected under steady-state conditions at $1.2\,\mathrm{V}$ (that is, for $V_{DS} + V_T=1.2\,\mathrm{V}$). In the backward sweep, however, the curve clearly deviates from steady state, as evidenced by the transition values between regimes and by $V_T$.
\par Note that for this first set of transient, output, and transfer curves simulations, the proposed model, which incorporates an effective gate voltage ($V_{\mathrm{G,eff}}$) into the traditional FET charge transport model \cite{inbook_horowitz2010}, provides broad insight into how the transient state of the gate voltage affects the performance and efficiency of EGTs. That is, when $t \geq 5\tau$, electrostatic equilibrium is reached in the EGOFET or OECT. From a macroscopic perspective, this analysis applies to EGOFETs and/or OECTs without loss of information. In both cases, mobility and capacitance are set to their equilibrium (maximum) values. Thus, all ionic dynamics are captured through the transient-time-dependent effective gate voltage.
\subsection{Double-Exponential Evolution of the Effective Gate Voltage}
\par
\begin{figure}[h]
    \centering
    \includegraphics[width=0.49\linewidth]{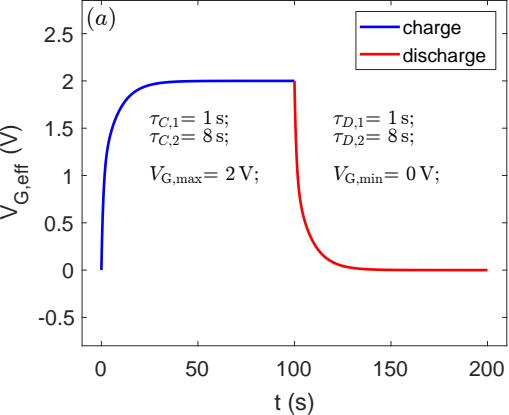}
     \includegraphics[width=0.49\linewidth]{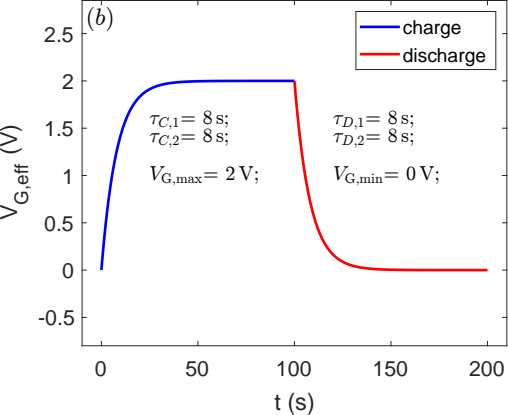}
     \includegraphics[width=0.49\linewidth]{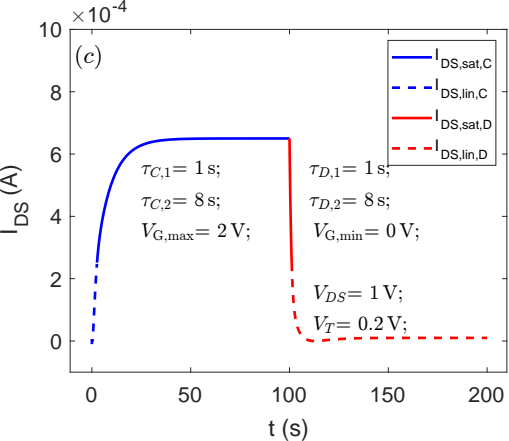}
     \includegraphics[width=0.49\linewidth]{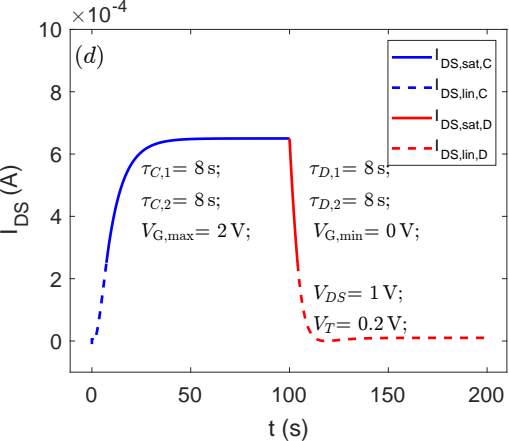}
    \caption{(a-b) $V_{\mathrm{G,eff}}(t)$ dependent on a double exponential with a double charging component and double discharging component. (c-d) Transient current as a function of the time. Parameters not shown into the graphs are the same performed in Figure \ref{fig:simple_exponential}, and all factors $f$ were used as $0.5$. }
    \label{fig:double_exp_CC}
\end{figure}

 While the single-exponential model assumes that the transient response is governed by a single dominant ionic relaxation process, many EGTs exhibit two competing ionic processes, making a double-exponential description of $V_{\mathrm{G,eff}}$ necessary. Figure~\ref{fig:double_exp_CC} shows the simulation results for a double-exponential profile governing $V_{\mathrm{G,eff}}$, as given by Eqs.~(\ref{eq_double_CC}) and~(\ref{eq_double_DD}). Different combinations of relaxation times produce markedly different temporal evolutions of $V_\mathrm{G,eff}$. 
\par Figure \ref{fig:double_exp_CC}(a) shows the $V_\mathrm{G,eff}$ profile when $\tau_{C,1}$ and $\tau_{C,2}$ have a relevant difference in values and (b) with equal transient time values. An analogous condition was performed to the equivalent equation for the discharging capacitor ($\tau_D$). See that the lowest $\tau$ value dominates the beginning of the curve (into the range of $t <  5\, \tau_{lower}$), while the highest $\tau$ value dominates the rest profile of the curve, as evident when comparing Figure \ref{fig:double_exp_CC}(a-b) with Figure \ref{fig:simple_exponential}(a-b) (for a simple exponential case). 
Figure \ref{fig:double_exp_CC}(c-d) shows the transient current with a region dominated by the saturation regime curve (dotted lines), and then the linear regime (solid lines), considering all factors $f=0.5$. 
\par
\begin{figure}[h]
    \centering
    \includegraphics[width=0.49\linewidth]{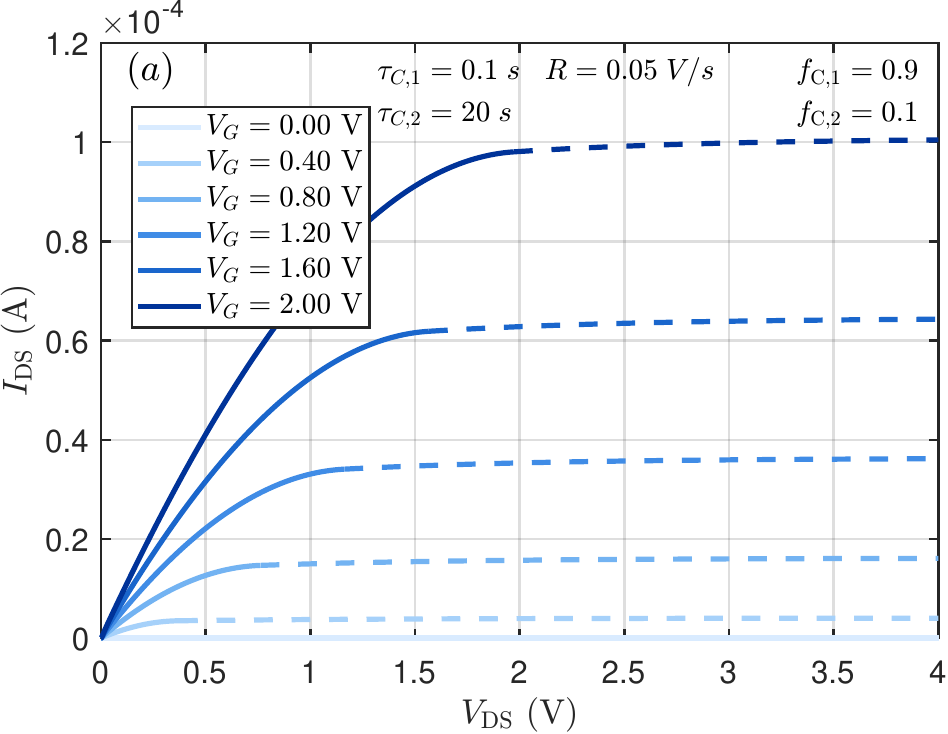}
    \includegraphics[width=0.49\linewidth]{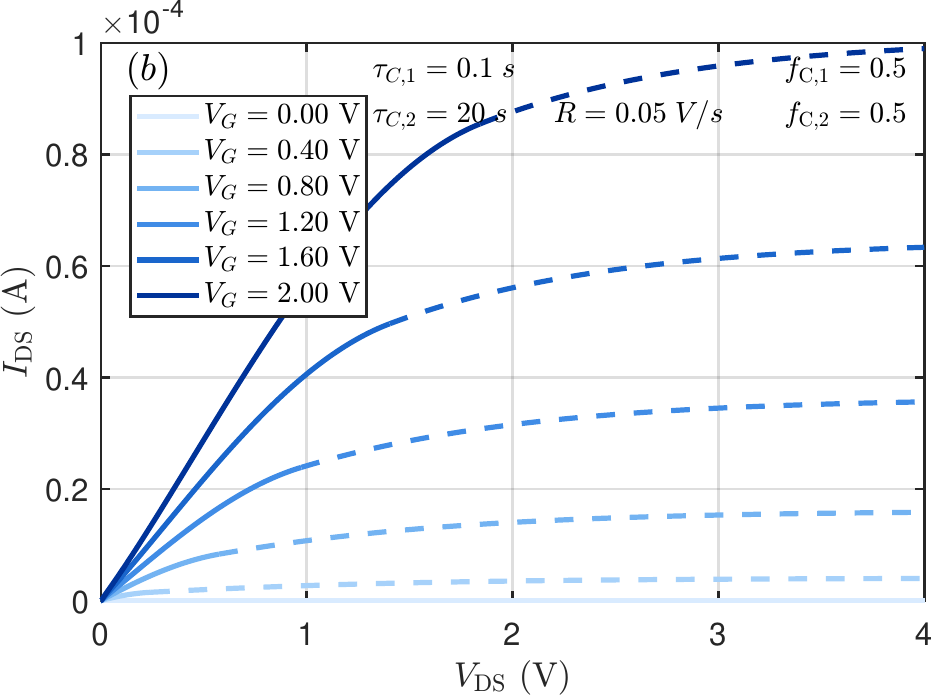}
    \includegraphics[width=0.49\linewidth]{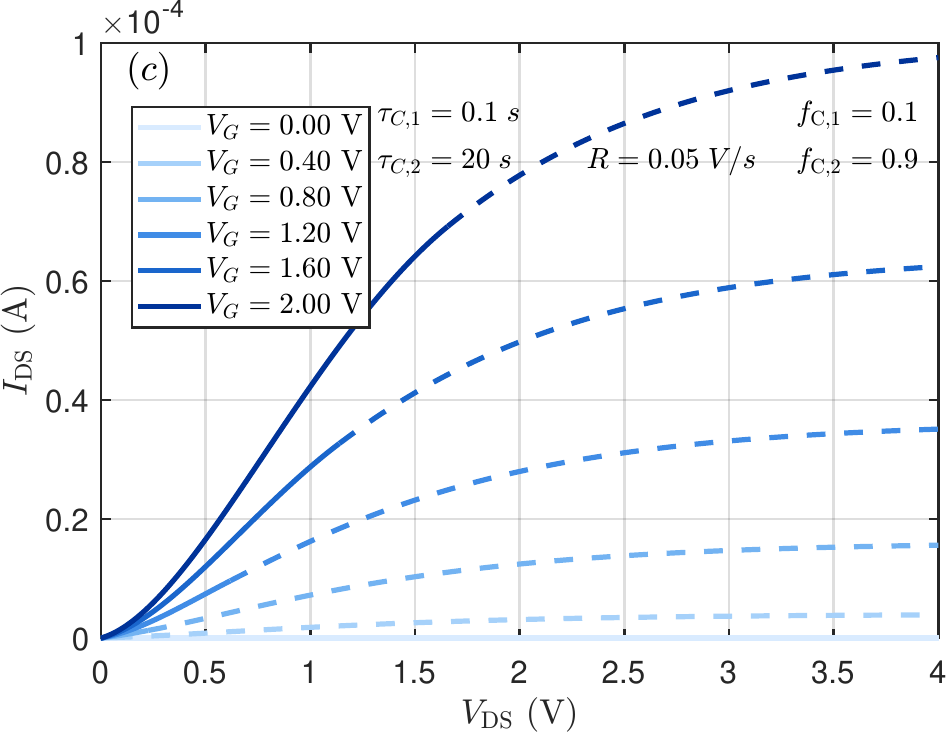}
    \caption{Output curves for an EGT in which $V_{\mathrm{G,eff}}$ is described by a double-exponential function (eq. \ref{eq_double_CC}). Solid lines correspond to the linear regime, while dashed lines indicate the saturation regime.}
    \label{fig_saida_dupla_carga_carga}
\end{figure}

 Some representative output curves obtained using the 
double-exponential model for $V_{\mathrm{G,eff}}$ 
(Eq. \ref{eq_double_CC}) are presented in Figure \ref{fig_saida_dupla_carga_carga}. 
In these simulations, two distinct transient time constants 
were kept fixed at $\tau_{C,1}=0.1$ s and $\tau_{C,2}=20$ s 
for all three cases (a--c), while the weighting factor 
$f_C$, which determines the relative contribution of each 
exponential term, was varied.
\par Figure \ref{fig_saida_dupla_carga_carga}(a) shows the output 
characteristics curve simulated using $f_{C,1}=0.9$ (and consequently $f_{C,2}=0.1$). It means that $90\%$ of the transient response is weighted by the shorter 
time constant. Consequently, the output characteristics 
exhibit the conventional transistor behavior, with a linear increase in drain current at low 
$V_{\mathrm{DS}}$, followed by a well-defined saturation 
regime.
\par In Figure \ref{fig_saida_dupla_carga_carga}(b), where both
transient processes contribute equally ($f_{C,1}=f_{C,2}=0.5$),
the output characteristics initially retain an approximately
linear dependence on $V_{\mathrm{DS}}$, indicating that the
faster transient process still plays a significant role in shaping the current response at low drain voltages.
However, as $V_{\mathrm{DS}}$ increases, the influence of
the slower process ($\tau_{C,2}=20$ s) becomes more
pronounced, resulting in a less well-defined saturation
regime. Finally, in Figure \ref{fig_saida_dupla_carga_carga}(c),
where the slower transient process accounts for 90\% of
the weighting factor ($f_{C,2}=0.9$), both the low-voltage
and high-voltage for $V_{\mathbf{DS}}$ regions are significantly affected.
In this case, the output characteristics deviate from
the conventional linear behavior at low $V_{\mathrm{DS}}$
and exhibit a markedly less pronounced saturation
at higher drain voltages.
\par
\begin{figure}[h]
    \centering
    \includegraphics[width=0.49\linewidth]{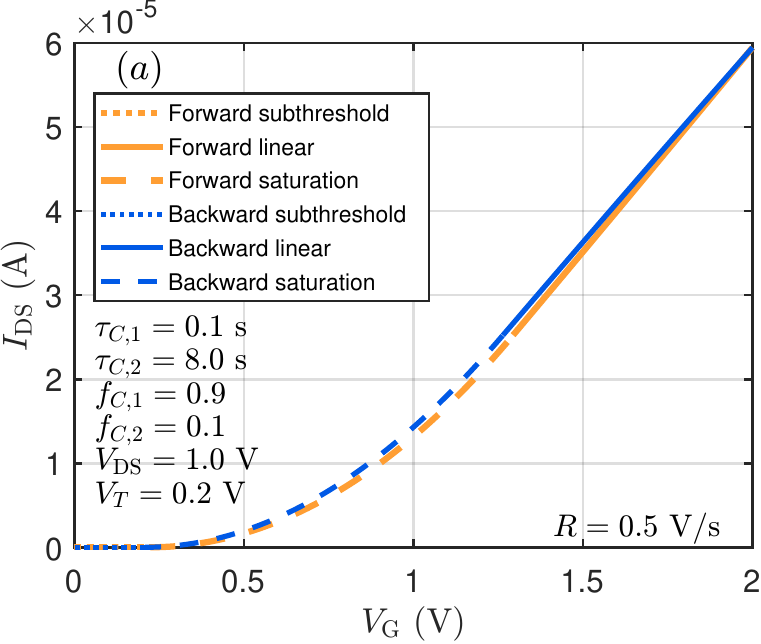}
    \includegraphics[width=0.49\linewidth]{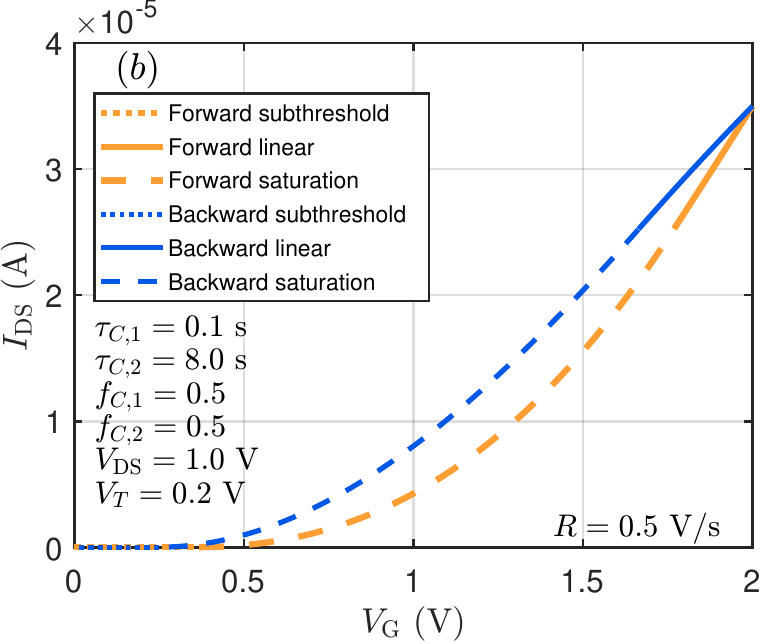}
    \includegraphics[width=0.49\linewidth]{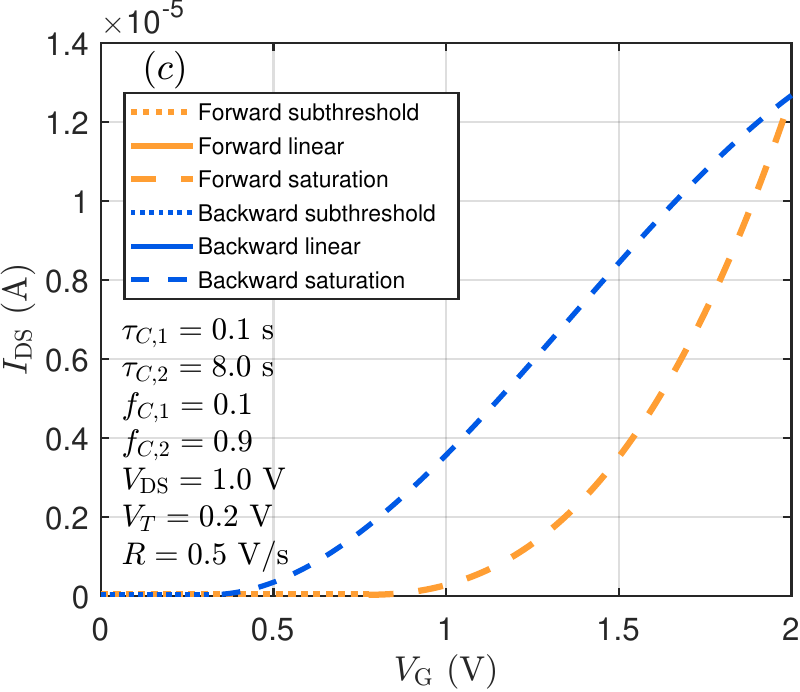}
    \caption{Cyclic transfer curves, considering that the forward and backward sweeps have a dependence on $V_{\mathrm{G,eff}}$ given by Eq.~(\ref{eq_double_CC}), since during the forward (orange lines) and backward (blue lines) sweep there is no electric field reversal and both operate under a charging condition. The different results (a,b,c) correspond to different weighting factors $f_\mathrm{C,1}$ and $f_\mathrm{C,2}$.}
    \label{fig_transf_carga_dupla}
\end{figure}

 The transfer characteristics obtained using the double-exponential charging model for 
$V_{\mathrm{G,eff}}$ (eq. \ref{eq_double_CC}) are presented in 
Figure \ref{fig_transf_carga_dupla}. 
In these simulations, the only variable were the weighting factors 
$f_{C,1}$ and, consequently, 
$f_{C,2}=1-f_{C,1}$, which determine the relative contributions of the two exponential terms. All the others device parameters were kept constant, including the two characteristic 
transient time constants, 
$\tau_{C,1}=0.1$ s and $\tau_{C,2}=8.0$ s. In Figure \ref{fig_transf_carga_dupla}(a), 
the transfer characteristics were simulated 
using $f_{C,1}=0.9$ (and $f_{C,2}=0.1$). Since the shorter time constant 
($\tau_{C,1}=0.1$ s) accounts for 90\% of the weighting, the resulting transfer curve exhibits relatively small hysteresis, indicating operation close to the steady-state regime. In contrast, when both transient processes contribute equally 
($f_{C,1}=f_{C,2}=0.5$), as shown in 
Figure \ref{fig_transf_carga_dupla}(b), 
a more pronounced hysteresis is observed along the transfer curve. Nevertheless, both the linear (solid lines) and saturation (dashed lines) regimes remain identifiable. Finally, Figure \ref{fig_transf_carga_dupla}(c) 
shows the transfer characteristics obtained using $f_{C,1}=0.1$ ($f_{C,2}=0.9$), where the slower transient process ($\tau_{C,2}=8.0$ s) dominates the effective gate-voltage response. 
Under these conditions, the hysteresis 
becomes significantly more pronounced, 
and the linear regime is no longer reached within the investigated gate-voltage range, where the subthreshold regime is particularly 
pronounced during the forward sweep, followed by the saturation regime, which persists until the sweep 
direction is reversed.
\subsection{Effective Gate Voltage under Competing Cation and Anion Dynamics}
\par The previous section considered two competing charging (or two competing discharging) processes separately. Here, the model is further generalized by allowing the contributions of both cation and anion dynamics to coexist, providing a more realistic description of ionic redistribution in electrolyte-gated transistors the transient time of cations and anions are different. Here, ions reach the interface and modulate the channel through competing contributions that promote accumulation and depletion (associated with anions and cations in a p-type EGT, respectively, or vise-versa for a n-type EGT). Although one process promotes accumulation (charging) and the other depletion (discharging) in the channel, the equation effectively combines and sum contributions from majority and minority carriers with different transient response times. Since both processes can occur simultaneously contributing to the transient current profile, the effective gate voltage may initially increase, decrease, or even exhibit non-monotonic behavior before reaching equilibrium. These processes strongly depend on the coupled dynamics of cations and anions at one interface (semiconductor/electrolyte) which can phenomenologically represent, e.g., the formation of the saturation regime (see Figure \ref{fig_EGT_modo_saturacao}), as discussed in Section \ref{secao_exponencial_dupla_cd}.  Another example in which interfacial behavior may strongly depend on the dynamics of both cations and anions is when a square-wave gate voltage alternates between positive and negative values, potentially reversing the local electric field at the semiconductor/electrolyte interface and promoting successive ionic rearrangements. This situation differs from a gate voltage pulsed between zero and a fixed bias of a single polarity. In the latter case, returning $V_{\mathrm{G}}$ to zero generally allows the previously established ionic distribution to relax, reducing the interfacial field rather than actively reversing it. This relaxation may involve ionic redistribution and diffusion toward a new equilibrium. However, because the local interfacial field also depends on the channel potential, the drain-source bias, and residual ionic charge, neither field reversal nor complete field neutralization is determined by $V_{\mathrm{G}}$ alone. That is one of the main novelty of the present model.
\par
\begin{figure}[h]
    \centering
    \includegraphics[width=0.49\linewidth]{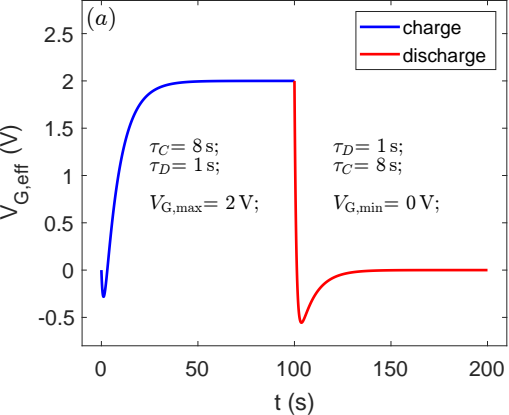}
   \includegraphics[width=0.49\linewidth]{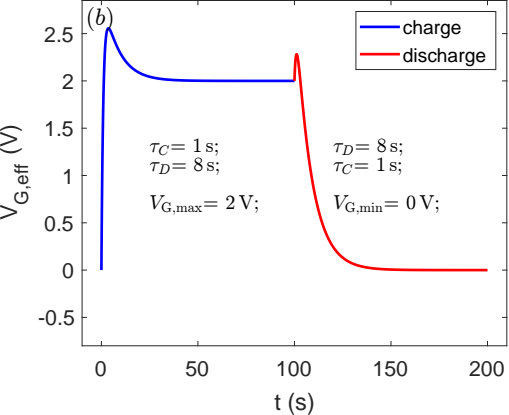}
   \includegraphics[width=0.49\linewidth]{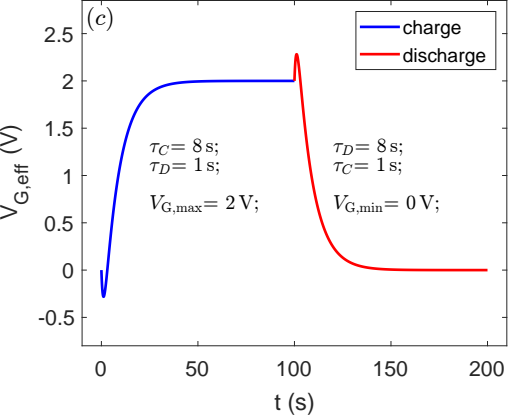}
   \includegraphics[width=0.49\linewidth]{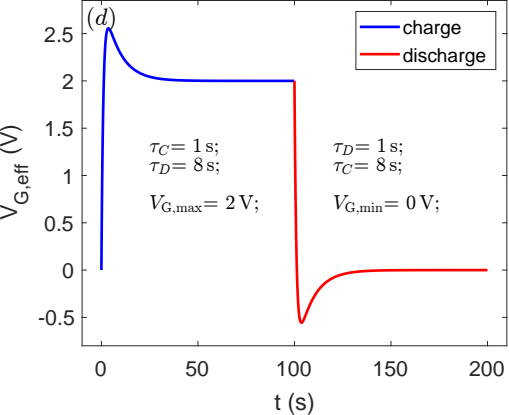}
   \includegraphics[width=0.49\linewidth]{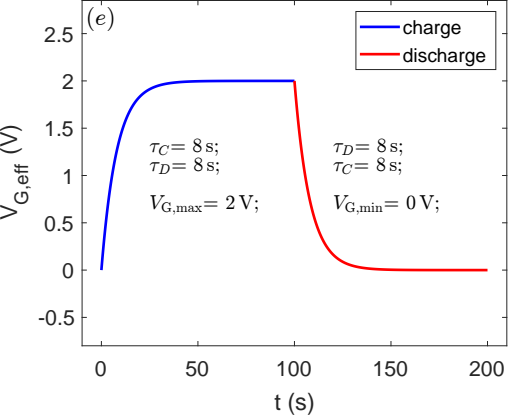}
   \includegraphics[width=0.49\linewidth]{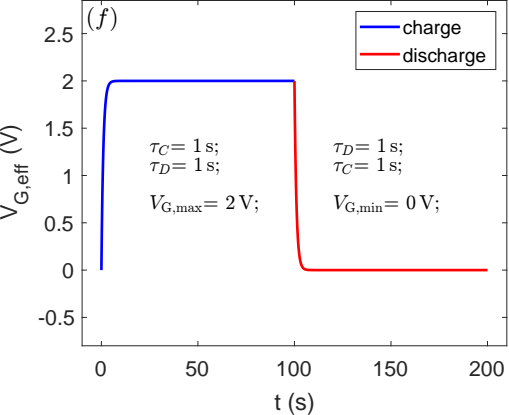}
    \caption{Effective gate voltage ($V_\mathrm{G,eff}$) profile dependent of a double exponential given by equations (\ref{eq_double_CD_charging}) and (\ref{eq_double_CD_discharging}), as a function of time. Blue line refers to charge profile domain, and red line to discharge profile domain. }
    \label{fig:double_CD}
\end{figure}

 The simulated $V_{\mathrm{G,eff}}$ transient curves in Figure \ref{fig:double_CD} are based on equations (\ref{eq_double_CD_charging}) and (\ref{eq_double_CD_discharging}). The parameters not described in the graphs are the same as those used in Figure \ref{fig:simple_exponential}. Here, $f_C=1.5$ and $f_D=0.5$ in equation (\ref{eq_double_CD_charging}) while $f_D=1.5$ and $f_C=0.5$ in equation (\ref{eq_double_CD_discharging}).   
\par A particularly important result is that spike-like transients emerge naturally from the competition between charging and discharging processes in Figure \ref{fig:double_CD}(a-d). No additional transport mechanisms or empirical correction terms are required, since the spikes arise solely from the temporal evolution of the effective gate voltage. The intensity, position and width of the spikes depend on the proportion of the transient time $\tau$ for the charging or discharging process. On the other hand, Figs. \ref{fig:double_CD}(e-f), obtained using identical charging and discharging time constants, do not exhibit a spike-like profile. Instead, the transient response is identical to that obtained using a single-exponential function. So, the first main conclusion is that different transient time (transient dynamics) of anions and cations in the electrolyte can promote these differentiated profiles with spikes. 
\par  Within the phenomenological framework adopted here, $V_{\mathrm{G,eff}}$ serves as a macroscopic quantity that captures the net influence of ionic relaxation on channel modulation. Changes in capacitance, charge-carrier mobility, local electrochemical potentials, and interfacial polarization may all contribute to the measured drain-current response. Although these mechanisms are physically distinct, their effects on the simulated current can be phenomenologically represented through $V_{\mathrm{G,eff}}$, without explicitly resolving or uniquely identifying their microscopic origins. In cases exhibiting current spikes, $V_{\mathrm{G,eff}}$ may transiently exceed the applied gate voltage, $V_G$. Here, this effective quantity should be interpreted as a measure of channel modulation within the transport model, rather than as a directly measurable interfacial voltage. The approach therefore describes the transient electrical response while leaving the microscopic interpretation open to further experimental investigation. For the exponential relaxation processes considered here, the response approaches its asymptotic value (the constant values used in the fixed parameters) approximately five times the longest relevant time constant ($t>5\tau$).
\par
\begin{figure}[h!]
    \centering
    \includegraphics[width=0.49\linewidth]{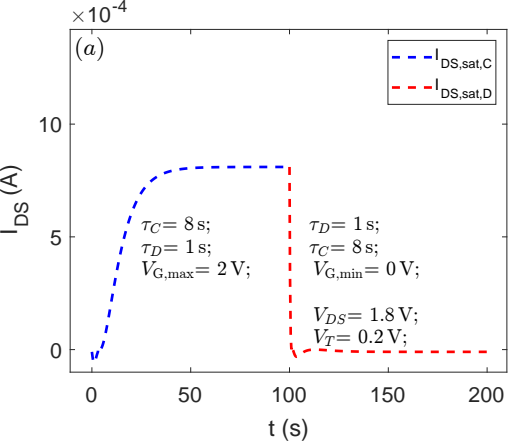}
   \includegraphics[width=0.49\linewidth]{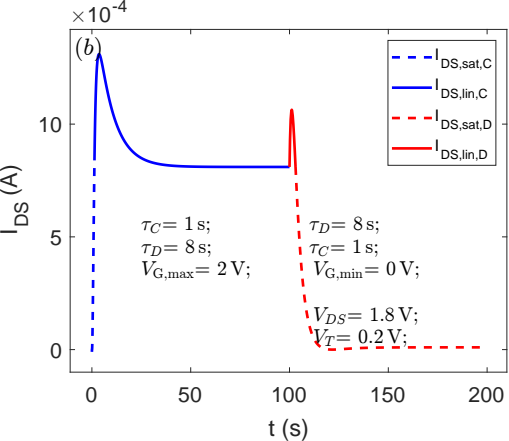}
   \includegraphics[width=0.49\linewidth]{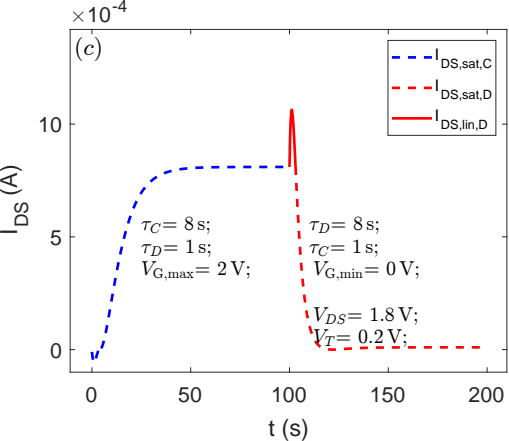}
   \includegraphics[width=0.49\linewidth]{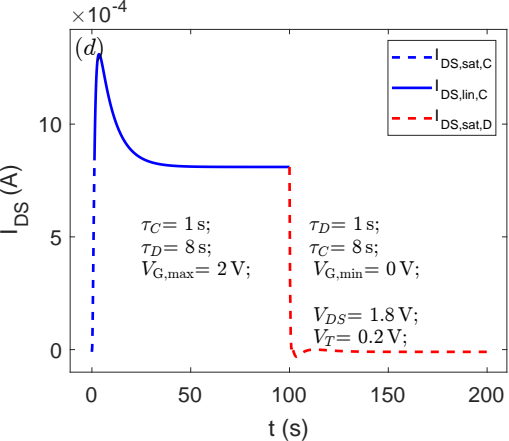}
   \includegraphics[width=0.49\linewidth]{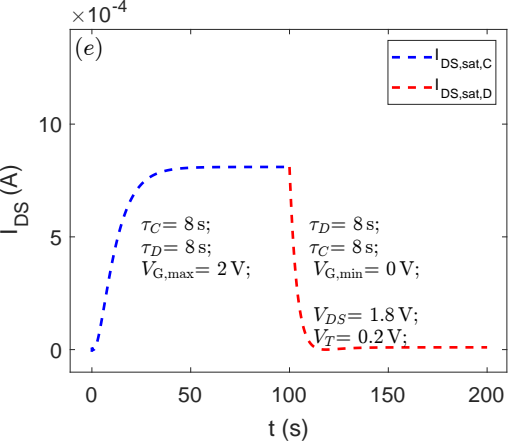}
   \includegraphics[width=0.49\linewidth]{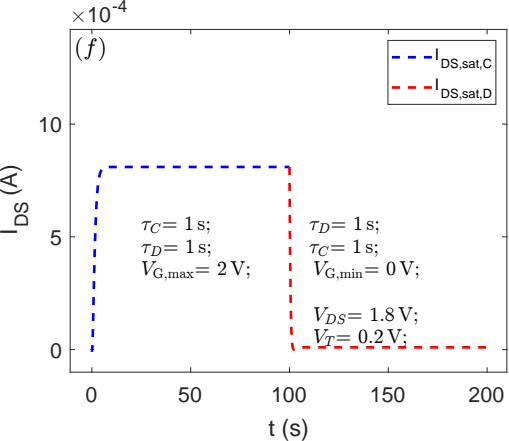}
    \caption{Output transient current ($I_{DS}(t)$) profile as a function of time, dependent of the $V_\mathrm{G,eff}$ conditions from Figure \ref{fig:double_CD}.}
    \label{fig:IDS_double_CD}
\end{figure}

 The $I_{DS}$ transient curves are analyzed in Figure \ref{fig:IDS_double_CD}, where the nonlinear dependence of the drain current on $V_\mathrm{G,eff}$ further accentuates these features, producing transient current profiles that resemble those frequently reported in neuromorphic EGTs as shown in Figure \ref{fig:IDS_double_CD}(a-d), for the same conditions as in Figure \ref{fig:double_CD}. 
As discussed in section (\ref{section_double_CD}), $V_\mathrm{G,eff}$ depicts dependence on a double exponential function with one charging (majority carries) term and another discharging (minority carries) term when: (i) anions and cations that compose the electrolyte have different time response; and (ii) the EGT operates under saturation regime, where there are both ions at the interface forming the equivalent to the accumulation and depletion layers promoting relevant domain to the transport. Therefore, the transient currents in Figure \ref{fig:IDS_double_CD} were simulated for majority saturation regime dominance, whose parameters are shown in each graph. 
\par These results demonstrate that the proposed effective-gate-voltage framework can reproduce a wide range of transient electrical responses simply by incorporating the time dependence of $V_{\mathrm{G,eff}}$ into the conventional FET transport equations.
\par
\begin{figure}[h]
    \centering
    \includegraphics[width=0.49\linewidth]{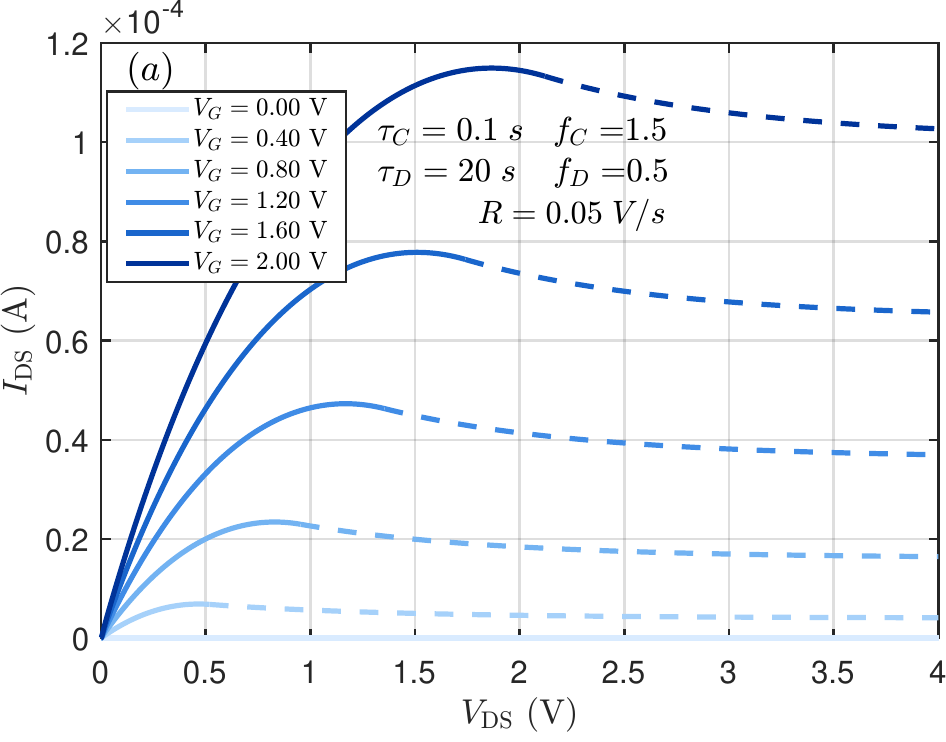}
    \includegraphics[width=0.49\linewidth]{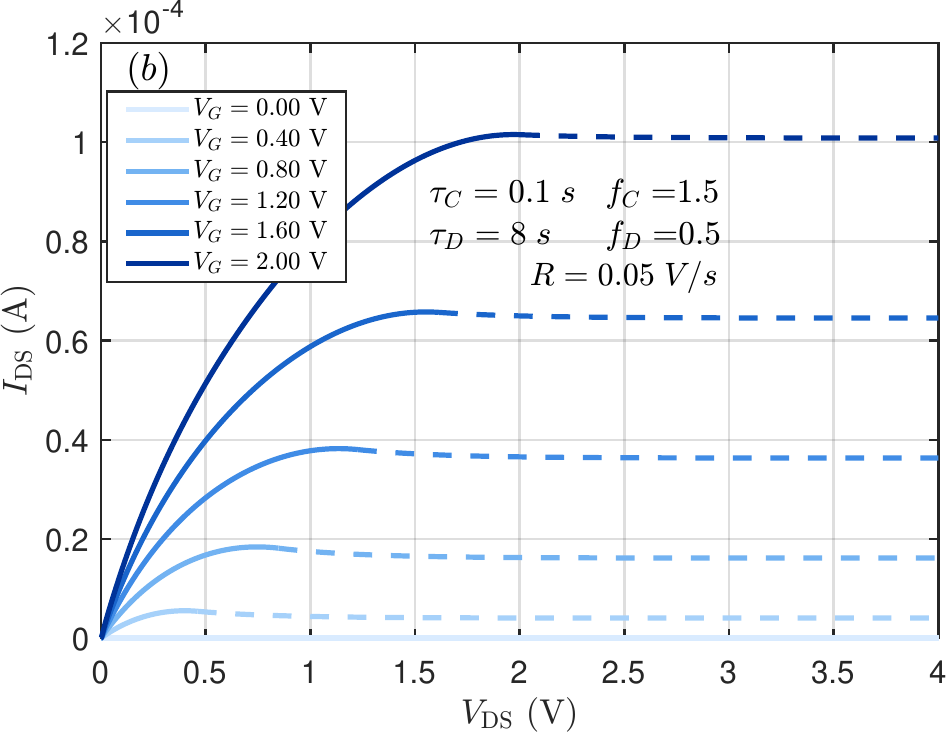}
    \includegraphics[width=0.49\linewidth]{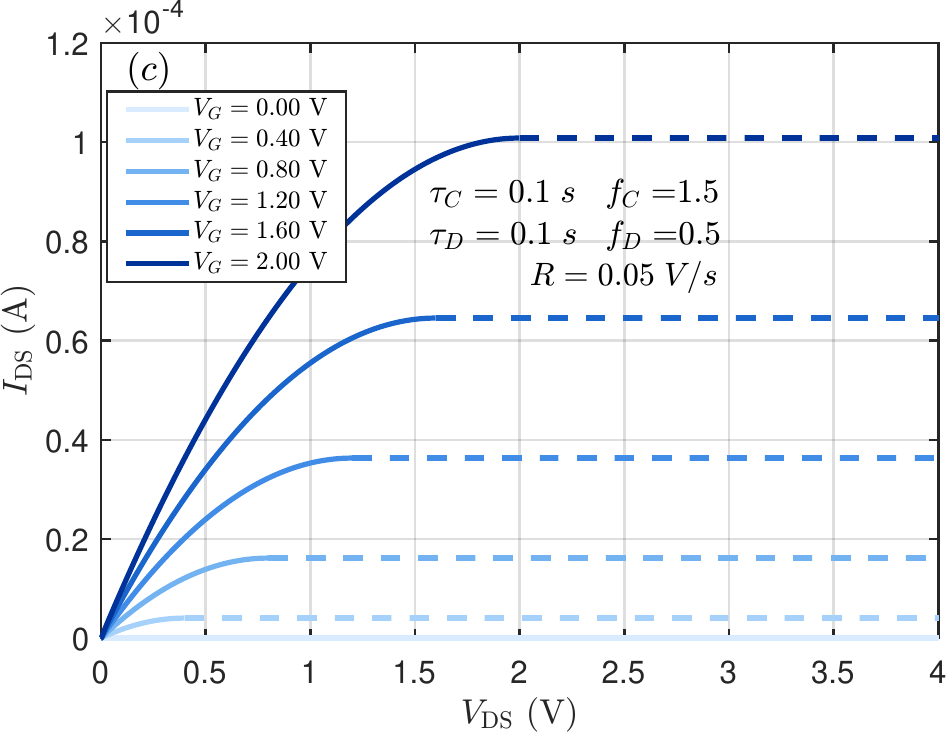}
    \includegraphics[width=0.49\linewidth]{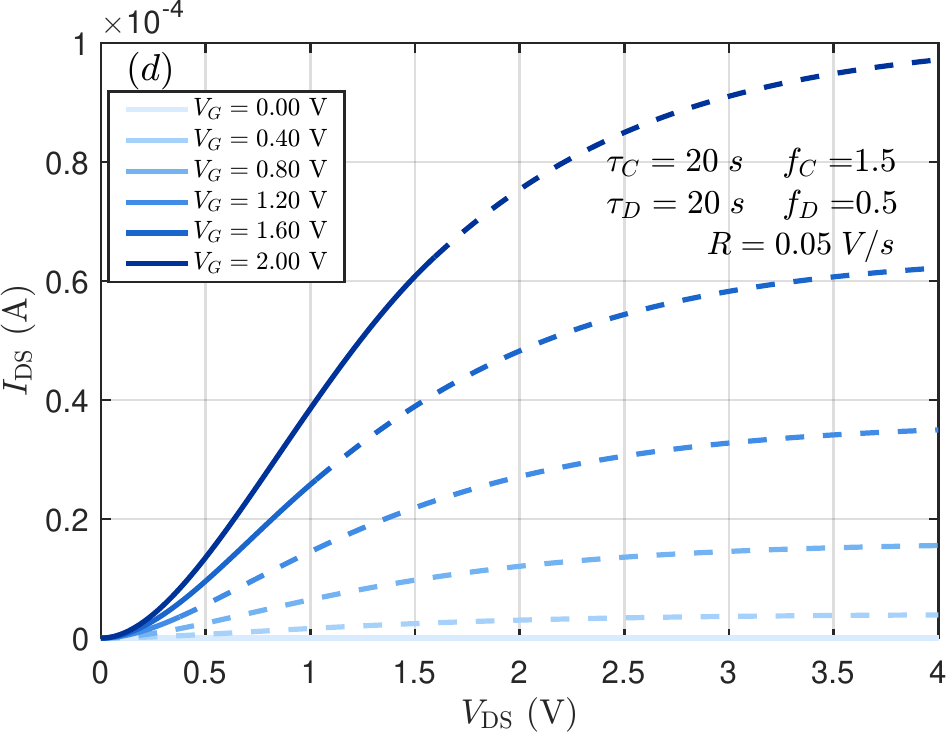}
    
    \caption{Output curves for an EGT in which $V\mathrm{G,eff}$ is described by a double-exponential function (eq. \ref{eq_double_CD_charging}). Solid
lines correspond to the linear regime, while dashed lines indicate the saturation regime.}
    \label{fig_saida_carga_descarga}
\end{figure}

 For the output curves, we examined the EGT response when $V_{\mathrm{G,eff}}$ depends on cation and anion dynamics with different response times. The resulting curves are shown in Figure \ref{fig_saida_carga_descarga}, with the parameters indicated in each panel. In Figure \ref{fig_saida_carga_descarga}(a), the transient time constants are $\tau_C=0.1\,\mathrm{s}$ and $\tau_D=20\,\mathrm{s}$, with significant differences in intensity between them. Under these conditions, a hump appears near the transition between the linear and saturation regimes, with a peak current exceeding the value reached toward the end of the saturation regime. Within the proposed model, this behavior is attributed to a rapid current increase associated with ion-induced carrier accumulation in the channel, followed by a delayed decrease associated with channel depletion. In Figure \ref{fig_saida_carga_descarga}(b), where $\tau_C=0.1\,\mathrm{s}$ and $\tau_D=8.0\,\mathrm{s}$, the smaller difference between the time constants produces a less pronounced hump, which is more apparent at lower $V_G$ values. %
Finally, when $\tau_C=\tau_D$, as shown in Figure \ref{fig_saida_carga_descarga}(c--d), the two exponential contributions reduce to a single-exponential expression, recovering the corresponding output curves already shown in Figure \ref{fig:saida_exp_simples} and demonstrating the consistency of the model in this limit. 
\par
\begin{figure}[h]
    \centering
    \includegraphics[width=0.49\linewidth]{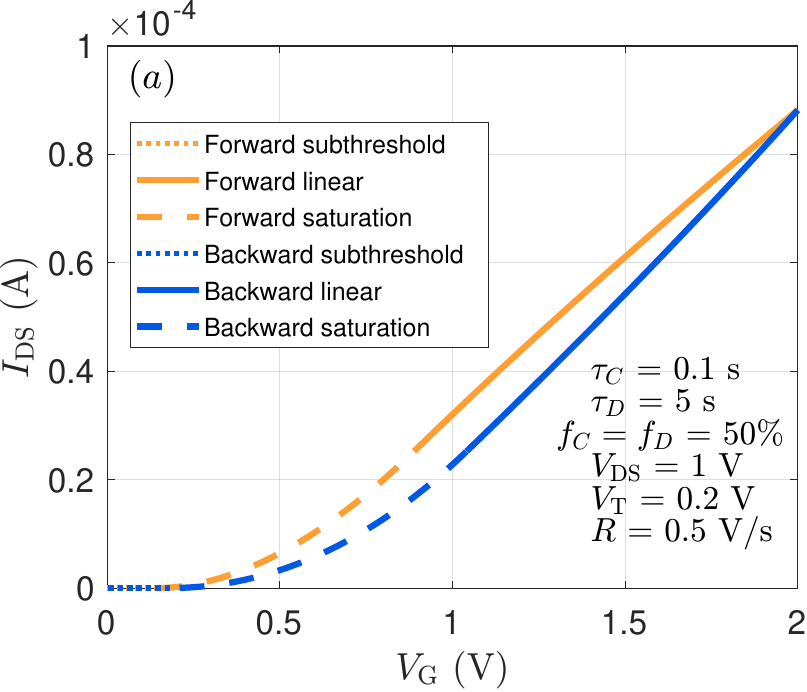}
    \includegraphics[width=0.49\linewidth]{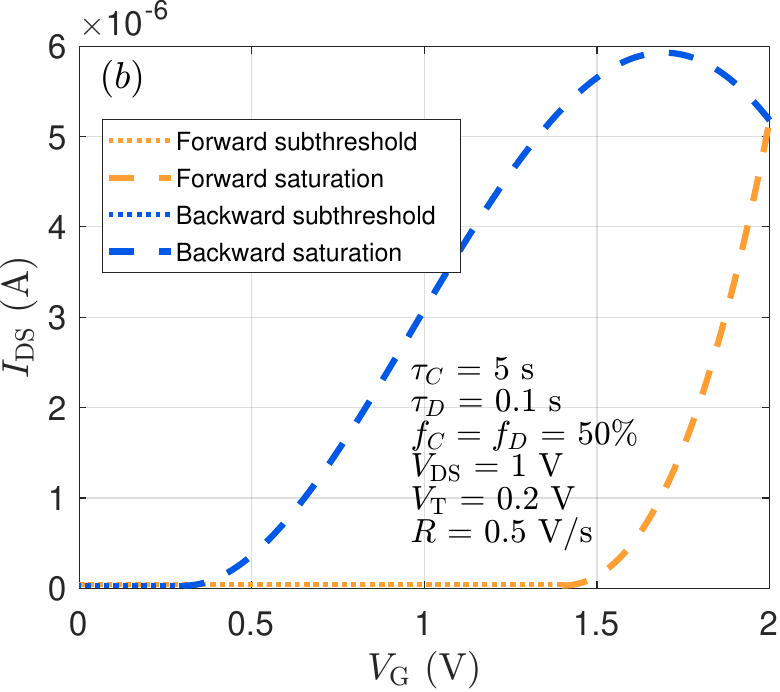}
    \includegraphics[width=0.49\linewidth]{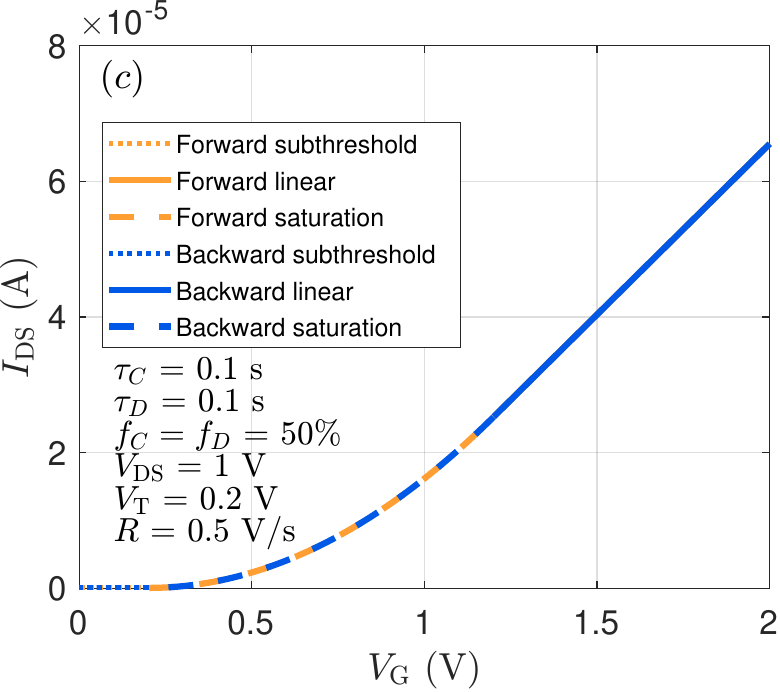}
    \includegraphics[width=0.49\linewidth]{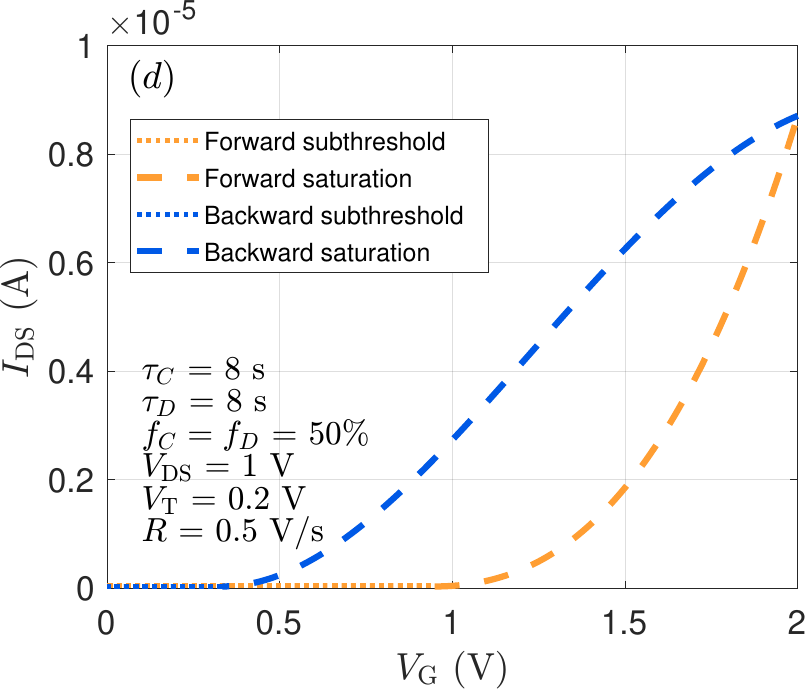}
    \caption{Cyclic transfer curves, considering that the forward and backward sweeps have a dependence on $V\mathrm{G,eff}$ given by
 Eq. (\ref{eq_double_CD_charging})  during the forward (orange lines) and backward (blue lines) sweep. The different results correspond to different combinations of transient times $\tau_C$ and $\tau_D$.}
    \label{fig_transf_double_exp_CD}
\end{figure}

 Figure \ref{fig_transf_double_exp_CD} shows the transfer curves obtained using $V_{\mathrm{G,eff}}$ from Equation (\ref{eq_double_CD_charging}) for both the forward and backward sweeps. In all panels, $f_C=1.5$ and $f_D=0.5$, representing competing contributions whose coefficients satisfy $f_C-f_D=1$. Figure \ref{fig_transf_double_exp_CD}(a), the time constant associated with carrier accumulation is $\tau_C=0.1\,\mathrm{s}$, whereas the slower contribution associated with channel depletion has a time constant of $\tau_D=5.0\,\mathrm{s}$. The resulting curve exhibits a small clockwise hysteresis loop and passes through both the saturation and linear regimes. 
\par In Figure \ref{fig_transf_double_exp_CD}(b), where $\tau_C=5.0\,\mathrm{s}$ and $\tau_D=0.1\,\mathrm{s}$, the hysteresis is much larger and counterclockwise. Furthermore, the maximum current occurs during the backward sweep rather than at the maximum applied $V_G$. Within the proposed model, this behavior is attributed to the rapid formation of the depletion layer and the slower development of the accumulation layer, which delays the current maximum until the backward sweep.
\par For $\tau_C=\tau_D=0.1\,\mathrm{s}$ and $\tau_C=\tau_D=8.0\,\mathrm{s}$, shown in Figure \ref{fig_transf_double_exp_CD}(c) and (d), respectively, the transfer curve profiles are identical to those in Figure \ref{fig:transf}(a) and (b), respectively, simulated using a single-exponential dependence of $V_{\mathrm{G,eff}}$.
\subsection{Validation of the Effective Gate Voltage Model Using Experimental Transient Currents}
\par To evaluate the applicability of the proposed model, particularly regarding the novelty of using a double-exponential function with different response times of cations and anions acting simultaneously, the analytical expressions were fitted to experimental transient currents of EGTs. For this verification, some experimental measurements were performed on an EGT using honey as the electrolyte layer and P3HT (poly(3-hexylthiophene-2,5diyl)) as semiconductor channel. The electrical characterization was based on a transient curve measurement with a constant $V_\mathrm{DS}$ and a square wave pulse on $V_\mathrm{G}$. Experimental details are described in the Appendix. In the graphs of this section, current and voltage values are presented as absolute values to facilitate the use of the model equations, which follow the sign convention for an n-type EGT.
\par
\begin{figure}[h!]
    \centering
       \includegraphics[width=0.49\linewidth]{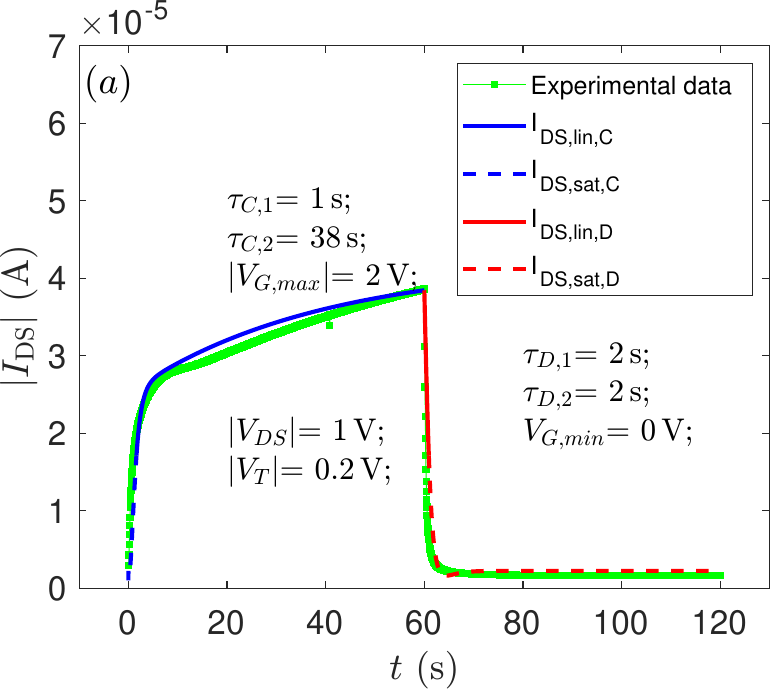}
    \includegraphics[width=0.49\linewidth]{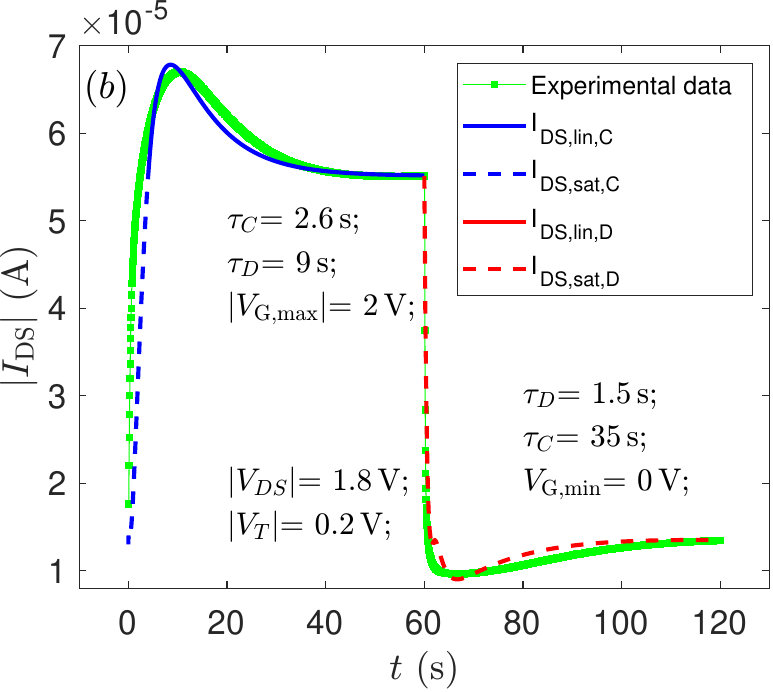}
    \caption{Experimental data (green
line with markers) of an EGT showing the transient current under two conditions: (a) mostly under linear regime ($V_{\mathrm{G,eff}}-V_T>V_{DS}$), and (b) mostly under saturation regime ($V_{\mathrm{G,eff}}-V_T \leq V_{DS}$). Simulated curves show the transition between the saturation regime (dashed lines) to linear regime (solid lines) as a response of the $V_\mathrm{G,eff}$ variation. Blue lines for charge equivalence and red lines for discharge.
    }
    \label{fig:dados_Wesley}
\end{figure}

 Figure \ref{fig:dados_Wesley} shows the transient current module ($|I_{\mathrm{DS}}(t)|$) of a p-type HGT (all experimental data are shown in green line with markers). The threshold voltage used to analyze the data is $|V_{T}|=0.2\,\mathrm{V}$, extracted from the transfer curve (not shown in the text) and the geometric factor is $W/L \approx 5000$. 
\par The parameters used to perform the transient curves in Figure \ref{fig:dados_Wesley}, were the pulse length of $60\,\mathrm{s}$ and, $V_G$ square wave between $-2\,\mathrm{V}$ and zero. For Figure \ref{fig:dados_Wesley}(a) $V_{DS}=-1.0\,\mathrm{V}$, while Figure \ref{fig:dados_Wesley}(b) $V_{DS}=-1.8\,\mathrm{V}$. It means that Figure \ref{fig:dados_Wesley}(a) shows a condition where $V_G-V_T>V_{DS}$ that fits into the linear regime according to \citeauthor{inbook_horowitz2010} model nomenclature \cite{inbook_horowitz2010}. But in the present model, it is worth remembering that $V_\mathrm{G,eff}$ has a variation from zero up to the applied value $V_G$, and Figure \ref{fig:dados_Wesley}(a) shows the simulation of the transition current from saturation (dashed lines) to linear regime (continuous lines). Anyway, the linear regime dominates the main part of the charge carriers transport, which means that there is an accumulation layer promoting the modulation along the  whole channel length. For this transient response, the experimental data cannot be satisfactorily described by the single-exponential model based on equations (\ref{eq_charging_capacitor}) and (\ref{eq_discharging_capacitor}). In contrast, the double-exponential formulation, incorporating two charging (blue curves) and two discharging (red curves) components equations (\ref{eq_double_CC}) and (\ref{eq_double_DD}), provides an excellent fit to the experimental data. 
\par To perform the simulation of the output current, one more term was added to both equations (\ref{eq_eff_currentEGT_saturation_regime}) and (\ref{eq_currentEGT_linear_regime}), that is, the residual current ($I_0$) that flows along the channel even when the gate voltage is zero. Recalling that the theory developed by \citeauthor{inbook_horowitz2010} \cite{inbook_horowitz2010} states that if an FET is operating under $V_G=0$ and $V_{DS}\neq 0$, there will be no current flowing through the channel. However, in practice, a finite drain current is always present and may not be negligible. This contribution is accounted for by the constant term $I_0$. The parameters used in Figure \ref{fig:dados_Wesley}(a) were $(W/L)\mu C_i=3.1\times 10^{-5}$, $V_{T}=0.2\,\mathrm{V}$ and $I_0=1.6\times10^{-6}\mathrm{A}$. Among the open parameters, it was obtained  $f_{C,1}=0.73$ for $\tau_{C,1}=1\,\mathrm{s}$ and $f_{C,2}=0.27$ for $\tau_{C,2}=38\,\mathrm{s}$, in equation (\ref{eq_double_CC}). So, $\tau_{C,1}=1\,\mathrm{s}$ dominates $73\%$ of the charge process performing a fast charging profile at the beginning of the curve, while $\tau_{C,2}=38\,\mathrm{s}$ depicts influence of only $27\%$ on the charging process, while in equation (\ref{eq_double_DD}) $f_{D,1}=f_{D,2}=0.5$ for $\tau_{D,1}=\tau_{D,2}=2\,\mathrm{s}$. Since the developed HGTs with P3HT channel do not have ions being diffused to the channel, as already showed in literature \cite{HGT_Jessica_2026}, the two charging terms refers to, e.g., two kinds of anions forming the accumulation layer. The fitting of the discharge process with two equal $\tau$'s is equivalent to do it with a simple exponential. Here it was maintained as a double exponential in agreement with the charge process with equal $\tau$.
\par The experimental data from Figure \ref{fig:dados_Wesley}(b) shows a condition where $V_G-V_T \leq V_{DS}$ fits into the saturation regime, according to \citeauthor{inbook_horowitz2010} model \cite{inbook_horowitz2010}. Again, the output current simulated shows the transition from saturation to linear regime, but now with a domain of the saturation regime where there is an accumulation and a depletion layer formed at the semiconductor/electrolyte interface. For this situation a spike appears in the curve. Data were fitted based on equations (\ref{eq_double_CD_charging}) and (\ref{eq_double_CD_discharging}), and the parameters used were: $(W/L)\mu C_i=2.57\times 10^{-5}$, $V_{T}=0.2\,\mathrm{V}$ and $I_0=1.35\times10^{-5}\mathrm{A}$. The product $(W/L)\mu C_i$ has a small difference compared to the value used to fit the graph from Figure \ref{fig:dados_Wesley}(a). Once the value of $V_{DS}$ has been changed, it is plausible to expect that the field effect mobility and/or capacitance can also be changed to a new value. In the literature, some works describe the dependence that, e.g., the field effect mobility can present with voltage \cite{modelo_Seidel_Luginieski}, and equivalent dependence of the effective capacitance \cite{Biscarini_model_effective_capacitance}. It happens once that different applied voltages ($V_G$ and/or $V_{DS}$) promote changes in the density of states of the semiconductor channel, mainly close to the electrolyte interface, which consequently changes the electrical properties that influence $\mu$ and $C$. It is emphasized here once again that the present model considers a constant value of $\mu$ and $C_i$, whose value is reached at the equilibrium, when the transport along the channel reaches steady state. Any oscillation and/or change in these values is accounted for within the variation of $V_\mathrm{G,eff}$, a macroscopic variable that can be incorporated into a phenomenological model without loss of information. The residual current $I_0$ increases by approximately one order of magnitude compared with that in Figure \ref{fig:dados_Wesley}(a). This increase is attributed to the higher drain-source voltage $V_{DS}$, which leads to a proportional increase in the off-state current.
\par In Figure \ref{fig:dados_Wesley}(b), the fitting was performed using Equations (\ref{eq_double_CD_charging}) and (\ref{eq_double_CD_discharging}), with equal weighting factors ($f$) of $50\%$ for each contribution. The free parameters obtained were: $\tau_{C}=2.6\,\mathrm{s}$ and $\tau_{D}=9.0\,\mathrm{s}$, in equation (\ref{eq_double_CD_charging}) that describes the charging process and;  $\tau_{D}=1.5\,\mathrm{s}$ and $\tau_{C}=35\,\mathrm{s}$ in equation (\ref{eq_double_CD_discharging}) for the discharge process. This means that during the equivalent charging process, the response time of the anions is $\tau_{C}=2.6\,\mathrm{s}$, competing with the $\tau_{D}=9.0\,\mathrm{s}$ related to the cations that form the depletion layer at the interface of the p-type EGT. Equivalent analysis can be done for the discharging process.
\par
\begin{figure}[h!]
    \centering
   \includegraphics[width=0.49\linewidth]{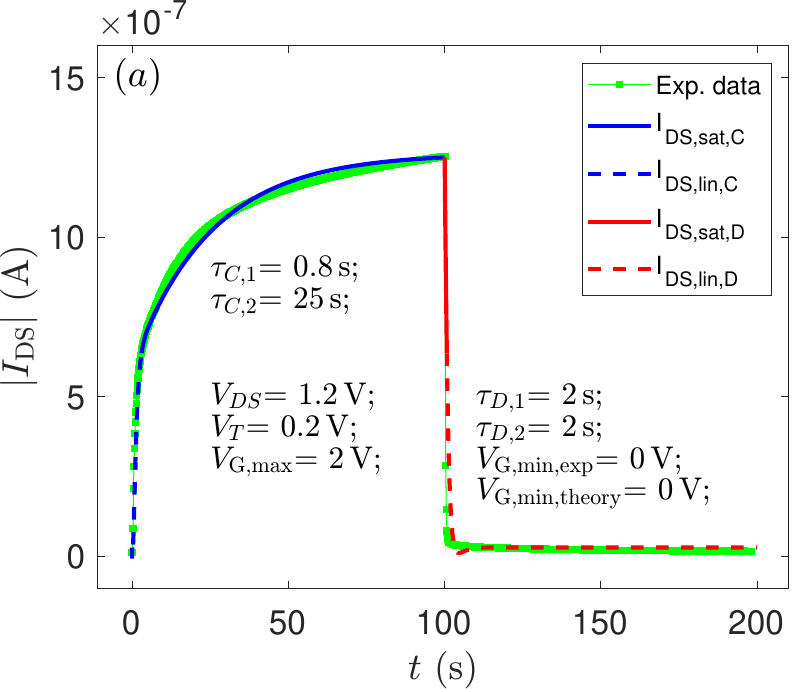}
     \includegraphics[width=0.49\linewidth]{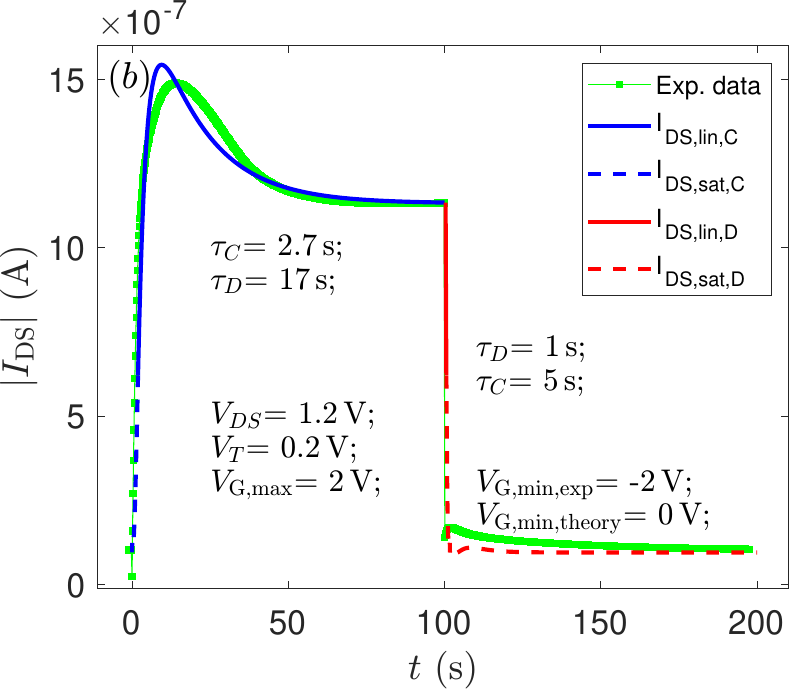}
    \caption{Experimental data (green dot and dash line) of an EGT operating with $V_{DS}=1.2\,\mathrm{V}$, showing the transient current under two conditions: (a) $V_G$ square wave pulsing between $2\,\mathrm{V}$ and zero, and (b) between $2\,\mathrm{V}$ and $-2\,\mathrm{V}$. Simulated curves show the transition between the saturation regime (dotted lines) to linear regime (solid lines) as a response of the $V_\mathrm{G,eff}$ variation. Blue lines for charge equivalence and ref lines for discharge.}
    \label{fig_Fit_Jessica}
\end{figure}

 The experimental data in Figure \ref{fig_Fit_Jessica} is also from a EGT based on honey as an electrolyte and P3HT as channel, and the geometric factor is $W/L \approx 70$. Both graphs were performed using $V_{\mathrm{DS}}=-1.2\,\mathrm{V}$, and the difference is built into the gate voltage with pulses between $-2\,\mathrm{V}$ and zero in Figure \ref{fig_Fit_Jessica}(a), and between $-2\,\mathrm{V}$ and $+2\,\mathrm{V}$ in Figure \ref{fig_Fit_Jessica}(b). The values performed in Figure \ref{fig_Fit_Jessica}(a) creates a condition with output current dominated by the linear regime and the theoretical fit was performed based on the double exponential profile from equations (\ref{eq_double_CC}) and (\ref{eq_double_DD}). 
The parameters used to fit data from Figure \ref{fig_Fit_Jessica}(a), were $(W/L)\mu C_i=8.7\times 10^{-7}$, $V_{T}=0.2\,\mathrm{V}$ and $I_0=1.0\times10^{-8}\mathrm{A}$. The factor $f_{C,1}=0.68$ for $\tau_{C,1}=0.8\,\mathrm{s}$ and $f_{C,2}=0.32$ for $\tau_{C,2}=25\,\mathrm{s}$, in equation (\ref{eq_double_CC}), while in equation (\ref{eq_double_DD}) $f_{D,1}=f_{D,2}=0.5$ for $\tau_{D,1}=\tau_{D,2}=2\,\mathrm{s}$. The values of $(W/L)\mu C_i$ and $I_0$ differ from those used in Figure \ref{fig:dados_Wesley}. These differences may be attributed to the different device geometries and applied voltages, which can affect the field-effect mobility \cite{modelo_Seidel_Luginieski}, effective capacitance \cite{Biscarini_model_effective_capacitance}, and off-state current due to different $V_{\mathrm{DS}}$ intensities. However, the values of $\tau_{\mathrm{C,1}}$ and $f_{\mathrm{C,1}}$ were similar between the two cases, whereas $\tau_{\mathrm{C,2}}$, associated with the less dominant contribution, differed. This suggests that the characteristic response times depend on the magnitudes of the drain and gate voltages.
\par For the situation in Figure \ref{fig_Fit_Jessica}(b) a new interpretation needs to be introduced. When there is a p-type EGT as in the present experimental part (with a P3HT semiconductor channel), and $V_G$ is pulsed between a negative voltage and zero, the interpretation is that negative $V_G$ promotes the modulation of the output current, proportional to the formed EDL layer (or doping), while when pulsing $V_G=0$ there is only a diffusion and reorganization of charges due to the lack of field at the interface resulting in the off-state. However, when pulsing a value of opposite bias in $V_G$, this value causes an inversion of the electric field formed by the EDL at the interface (or doping/dedoping). In other words, it makes the movement of anions and cations relevant in this system, even if the applied voltage domain results in transport mostly in the linear regime. That was explored in the graph in Figure \ref{fig_Fit_Jessica}(b), where spikes appear again in the output signal response. For Figure \ref{fig_Fit_Jessica}(b), the parameters used in the simulation are: $(W/L)\mu C_i=7.1\times 10^{-7}$, $V_{T}=0.2\,\mathrm{V}$ and $I_0=1.1\times10^{-7}\mathrm{A}$. Since the model is based on FET equations for accumulation-mode operation, the experimental gate voltage of $V_G=+2\,\mathrm{V}$ is taken as the zero-voltage reference in the simulations. The weight factor in Equations (\ref{eq_double_CD_charging}) and (\ref{eq_double_CD_discharging}) have $50\%$ of contribution each one. In equation (\ref{eq_double_CD_charging}), the extracted parameters from the simulation were $\tau_{C}=2.7\,\mathrm{s}$ and $\tau_{D}=17\,\mathrm{s}$, where the transient time for charging process is quite similar to the obtained from Figure \ref{fig:dados_Wesley}(b), the dominant term. In equation (\ref{eq_double_CD_discharging}) for the discharge process, the parameters were $\tau_{D}=1\,\mathrm{s}$ and $\tau_{C}=5\,\mathrm{s}$. Comparing the parameters from Figure \ref{fig_Fit_Jessica}(a) and (b), the product $(W/L)\mu C_i$ are quite similar, and one main difference is related to the off-current ($I_0$) that presents approximately one order of magnitude of difference. Anyway, the parameter $I_0$ is not a free parameter, and the used value is extracted from experimental off-current intensity. From the fitted transient time values obtained, an additional conclusion is to realize that the time response is not unique to a certain EGT structure, but also depends on the $V_G$ intensity, and also its intensity in relation to $V_{DS}$. Taken together, the experimental data and theoretical fits demonstrate the versatility of this phenomenological model in extracting parameters that can provide insight into the relative contributions of cation and anion dynamics to EGT operation.
\section{Conclusion}
 This work presents a phenomenological model for describing transient charge transport in EGTs through the concept of an effective gate voltage, $V_\mathrm{G,eff}(t)$. Rather than assuming that the applied gate voltage directly modulates the semiconductor channel, the proposed model introduces $V_\mathrm{G,eff}$ as the time-dependent electrical stimulus resulting from ionic redistribution within the device. Incorporating $V_{\mathrm{G,eff}}(t)$ into the conventional FET transport equations enables transient drain currents to be described without modifying the underlying electronic transport formalism. The model naturally accommodates both single and double-exponential descriptions of $V_{\mathrm{G,eff}}(t)$, corresponding to systems governed by one or two dominant ionic relaxation processes. For the simulated output curves, the model reproduced and provided a phenomenological interpretation of nonlinear behavior at low $V_{\mathrm{DS}}$, as well as a hump near the transition between the linear and saturation regimes, where the current exceeds its final saturation value. In the transfer curves, hysteresis emerged naturally from the finite response times, exhibiting both clockwise and counterclockwise profiles. The model also reproduced cases in which the maximum current occurred during the backward sweep rather than at the maximum $V_{\mathrm{G}}$. Another important outcome of the model is the physical interpretation of spike-like transient currents as a natural consequence of the distinct relaxation times of cations and anions. Rather than requiring additional transport mechanisms, these features emerge directly from the temporal evolution of the effective gate voltage. The proposed model therefore provides a unified interpretation of transient responses in electrolyte-gated transistors operating in both the linear and saturation regimes. The proposed framework may also offer physical insight into other devices involving coupled ionic-electronic transport. The agreement with the experimental transient currents demonstrates the applicability of the proposed model and shows that the extracted characteristic times depend not only on the EGT architecture but also on the electrical operating conditions, including the gate-voltage magnitude, the history of bias, and the relative values of $V_G$ and $V_{DS}$. By introducing the effective gate voltage as the central quantity governing transient channel modulation, the proposed modeling provides a simple, physically meaningful, and general approach to interpret ionic-electronic coupling in EGTs while preserving the conventional FET transport formalism.\\
\appendix{\textbf{Appendix: Device Fabrication and Electrical Characterization}}
\label{appendix}
\par The EGT structure is composed by gold source and drain electrodes, with a coplanar gold contact as a gate. P3HT was used as semiconductor, and honey as electrolyte. Substrates with gold electrodes were sequentially sonicated in acetone, ultrapure deionized water, and isopropyl alcohol for $15 \, \mathrm{min}$ in each solvent. After drying, they were treated with UV--ozone for $15 \, \mathrm{min}$. P3HT solution and deposition was performed as in literature \cite{HGT_Jessica_2026}, using P3HT  with 98\% purity, average molecular weight $M_\mathrm{w} = 75$~kDa, obtained from Sigma-Aldrich, resulting in a film with $\sim 60\, \mathrm{nm}$. A droplet of $\sim 10\, \mu\mathrm{L}$ of honey produced by \textit{Apis-mellifera} bees was used as the electrolyte without any further treatment. The honey droplet covered both the channel and gate areas. The channel width-to-length ratios were $W/L \approx 5000$ and $W/L \approx 70$ for the EGTs used for electrical characterization in Figure \ref{fig:dados_Wesley} and Figure \ref{fig_Fit_Jessica}, respectively. The gate area was approximately $5\,\mathrm{mm^2}$. All measurements were performed in a dark room under ambient atmosphere and room temperature using a \textit{Keithley} 2602 dual source meter.\\
\begin{acknowledgments}
K. Seidel, J. Serbena and J. Patrzyk thank to Conselho Nacional de Desenvolvimento Científico e Tecnológico - CNPq, Grant 404141/2024-2. The all authors thank to  Ministério da Ciência, Tecnologia e Inovações – MCTI, CNPq and Associação Brasileira de Estudo das Abelhas – A.B.E.L.H.A. for financial support (grant 401522/2022-9). J. Patrzyk thanks Coordenação de Aperfeiçoamento de Pessoal de Nível Superior - Brasil (CAPES) - Finance Code 001 for
funding grant. J. Serbena and K. Seidel thank CNPq, Grant 307209/2022-9 and 302406/2025-5, respectively; and INCT project Advanced Quantum Materials, involving the Brazilian agencies CNPq (Proc. 408766/2024-7), FAPESP (Proc. 2025/27091-3), CAPES. Artificial intelligence tools were used to generate some of the illustrative elements in Figure~4. The authors reviewed and verified the final figure and take full responsibility for its content.
\end{acknowledgments}

\bibliography{apssamp}

\end{document}